\documentclass[aps,prx,onecolumn,superscriptaddress,nofootinbib]{revtex4-2}
\usepackage{amsthm, amssymb, amsmath}
\usepackage{graphicx} 
\usepackage{dsfont}
\usepackage{braket}

\usepackage{xcolor}
\usepackage[colorlinks=true,linkcolor=blue!50!black,citecolor=blue!50!black,urlcolor=blue!50!black]{hyperref}
\usepackage[capitalise,nameinlink]{cleveref}

\definecolor{darkred}{rgb}{0.78, 0.03, 0.08}

\newtheorem{result}{Result}

\begin{document}

\title{An alternative approach to nonlocality: The one-sided Bell polytope}
\author{Anna Steffinlongo}
    \affiliation{ICFO - Institut de Ciencies Fotoniques, The Barcelona Institute of Science and Technology, 08860 Castelldefels, Spain}

\author{Martin J. Renner}
    \affiliation{ICFO - Institut de Ciencies Fotoniques, The Barcelona Institute of Science and Technology, 08860 Castelldefels, Spain}
\date{\today}

\begin{abstract}
Local correlations are usually described by the local polytope, the set of correlations that admit a local hidden-variable model. Its facets are the tight Bell inequalities, but complete lists of them are known only for small scenarios. Here we introduce an alternative, one-sided approach to Bell nonlocality. We fix a distribution over the deterministic strategies of one party, Alice, and characterise the correlations that a local model with this distribution can produce for each measurement setting of the other party, Bob. It turns out that this set is significantly simpler to characterise: for binary measurements of Bob, it forms a zonotope, and in general it is a Minkowski sum of simplices. A key feature of these polytopes is that the orientations of their facets are simple to characterise and the number of facets does not scale with the number of Bob's settings. This allows us to show that for any fixed scenario of Alice (her number of inputs and outputs) a finite number of Bob's settings always suffices to reveal nonlocality. We apply this approach to the relation between measurement incompatibility and Bell nonlocality. We show that three noisy Pauli measurements, although incompatible for visibilities above $1/\sqrt3$, cannot lead to Bell nonlocality up to the visibility $1/\sqrt2$, for any shared state and any measurements of Bob. This threshold is tight.
\end{abstract}

\maketitle

\section{Introduction}

Bell's theorem states that the predictions of quantum theory cannot be reproduced by any local hidden-variable model~\cite{Bell64}. Measurements on entangled systems can violate Bell inequalities, and such Bell nonlocality is by now one of the most firmly established features of quantum theory, confirmed in loophole-free experiments~\cite{Hensen15,Giustina15,Shalm15}, as well as a resource for quantum information processing, for instance in device-independent protocols~\cite{Ekert91,Acin07,Pironio10,Supic20}. For a review, see Ref.~\cite{Brunner14}. Typically, Bell nonlocality is certified via the violation of a Bell inequality. For fixed numbers of settings and outcomes, the local correlations form a polytope, the \emph{local polytope} or \emph{Bell polytope}~\cite{Fine82,Pitowsky89}. The vertices of this polytope are the local deterministic strategies and the facets of that polytope are the tight Bell inequalities. Together these tight Bell inequalities determine exactly which correlations are local or nonlocal. In fact, nonlocal correlations are those lying outside of the local polytope, a fact that can be certified via the violation of a tight Bell inequality.

However, the number of local deterministic strategies scales exponentially with the number of inputs of the two parties. For this reason, deciding whether a certain set of correlations is local or nonlocal is computationally hard~\cite{Pitowsky89,Pitowsky91}, and complete lists of Bell inequalities are known only for small input scenarios. For instance, in the case of two parties with two settings of two outcomes each, the only tight Bell inequality is the CHSH inequality~\cite{CHSH69,Fine82,Fine82b, Pironio14}. For three binary settings, another Bell inequality, typically referred to $I_{3322}$ appears additional to the CHSH inequality~\cite{Sliwa03,CG04,Pironio05}. Beyond that, already for two parties with four binary settings each, all Bell inequalities were found only after considerable effort~\cite{BrunnerGisin08,CruzeiroGisin19,JesusCruzeiro22}.

In this work, we propose a different approach to characterise (non-)local correlations, which we call the one-sided approach. We fix a probability distribution $q$ over the deterministic strategies of one party, Alice, and ask what are the correlations that the other party, Bob, can reproduce in a local way. We call the set of such correlations the \emph{one-sided Bell polytope}. As we show, a behaviour is local if and only if there exists a distribution $q$ that reproduces Alice's marginals, such that the correlations of every setting of Bob lie in this one-sided Bell polytope. It turns out that the one-sided Bell polytope has many geometric features that make it significantly simpler to characterise than the ordinary Bell polytope. In fact, as we will show, the one-sided Bell polytope is a zonotope whenever Bob has binary outcomes and, more generally, it is a Minkowski sum of simplices for a general number of outcomes for Bob.

Due to the geometry of these polytopes, we can show that the directions of its facets do not depend on the specific distribution $q$. The facet normals can thus be computed once for each scenario, and deciding locality becomes a single linear program in $q$ with finitely many conditions, independent of how many settings Bob has. This also allows us to show that a finite number of Bob's settings that depends only on Alice's scenario always suffices to reveal nonlocality, a bound obtained independently in Ref.~\cite{ZambriniGisin2026}. Previously, such a bound was known for instance when Alice has two binary measurements, where the CHSH inequality is the only tight Bell inequality for any number of settings and outcomes of Bob, so that two settings of Bob suffice~\cite{Pironio14}. When the correlations are nonlocal, the linear program also yields a Bell inequality that they violate, and for quantum measurements, Bob's best measurement for each condition is found with a semidefinite program.


Our approach is particularly well suited for Bell scenarios in which one party, Alice, has a small amount of settings and outputs. In fact, we apply our approach to a Bell scenario, in which Alice applies one of the three noisy Pauli measurements and determine the critical visibility at which this set cannot demonstrate Bell nonlocality, no matter which state Alice and Bob share, and no matter which measurements (POVMs) Bob applies. This question is central, for example, to the relation between measurement incompatibility~\cite{Guhne23} and Bell nonlocality, since incompatibility is necessary for Bell nonlocality but not sufficient~\cite{QBHB16,BV18,HQB18}. For three noisy Pauli measurements that are incompatible but pairwise jointly measurable, it was previously conjectured that these measurements cannot lead to Bell nonlocality~\cite{QVB14}. The difficulty for this kind of problem is typically that this requires considering all the measurements that the other party could perform, possibly infinitely many. In our approach, we can show that such a problem can always be reduced to a finite set of inequalities.

The paper is organised as follows. In Sec.~\ref{sec:preliminaries}, we introduce the notation. In Sec.~\ref{sec:binary}, we derive the locality linear program for binary measurements of Bob and in Sec.~\ref{sec:examples} we illustrate it with two explicit examples, one local and one nonlocal. In Sec.~\ref{sec:general} we extend it to any number of outcomes. In Sec.~\ref{sec:quantum}, we consider fixed quantum measurements of Alice, and in Sec.~\ref{sec:pauli} we apply the method to the noisy Pauli measurements. Finally, we discuss our results and further applications in Sec.~\ref{sec:discussion}.

\section{Preliminaries}\label{sec:preliminaries}
Let $p(a,b|x,y)$ denote some non-signalling correlations, for instance the probabilities observed in a bipartite Bell experiment, where $x$ and $y$ label the measurement settings of Alice and Bob, and $a$ and $b$ their respective outcomes.
Alice has $m_A$ measurement settings $x\in\{1,\ldots,m_A\}$, and setting $x$ has $k_x$  outcomes $a\in\{1,\ldots,k_x\}$. Similarly, Bob has $m_B$ measurement settings $y\in\{1,\ldots,m_B\}$, each with $k_B$ outcomes $b\in\{1,\ldots,k_B\}$. We consider the scenario in which Alice's measurements are fixed, while Bob is free to choose both his measurements and their number. In particular, we allow Bob to have an arbitrary, potentially infinite, number of measurement settings, while keeping the number $k_B$ of outcomes per measurement fixed, $b\in\{1,\ldots,k_B\}$.

Our goal is to determine whether the resulting no-signalling correlations admit a local hidden-variable model for every measurement that Bob may perform. A no-signalling probability distribution satisfies the following relations:
\begin{align}
    p_A(a|x)&:=\sum_b p(a,b|x,y)=\sum_b p(a,b|x,y')\\
    p_B(b|y)&:=\sum_a p(a,b|x,y)=\sum_a p(a,b|x',y).
\end{align}
This means that Alice's marginal probabilities
$p_A(a|x)$ do not depend on $y$, and similarly Bob's marginal probabilities $p_B(b|y)$ do not depend on $x$.

A behaviour $p(a,b|x,y)$ is Bell-local if it admits a local hidden-variable decomposition of the form
\begin{equation}
    p(a,b|x,y)
    =
    \sum_\lambda q_\lambda\,
    p_A(a|x,\lambda)\,
    p_B(b|y,\lambda),
    \label{eq:local_decomposition}
\end{equation}
where $q_\lambda\geq0$, $\sum_\lambda q_\lambda=1$, and
$p_A(a|x,\lambda)\geq 0$ and $p_B(b|y,\lambda)\geq 0$, with $\sum_a p_A(a|x,\lambda)=1$ and $\sum_b p_B(b|y,\lambda)=1$, are the local probabilities of Alice and Bob, respectively.
Since Alice's local response functions can always be taken to be deterministic~\cite{Fine82,Fine82b}, 
we may equivalently write
\begin{equation}
    p(a,b|x,y)
    =
    \sum_\lambda q_\lambda\,
    \delta_{a,\lambda_x}\,
    p_B(b|y,\lambda),
    \label{eq:local_decomposition_deterministic}
\end{equation}
where $\lambda_x$ is the fixed outcome assigned to Alice's measurement setting $x$. Then, each $\lambda=(\lambda_x)_x$ denotes one of Alice's deterministic strategies, and we denote their set by $\Lambda$, which has $|\Lambda|=\prod_{x=1}^{m_A}k_x$ elements. Note that the weights $q_\lambda$ are independent of Bob's measurement setting $y$~\cite{Fine82b,Pironio14}.

Throughout, we use the simplest nontrivial scenario that captures the geometric construction as a running example: Alice has three binary measurements, and Bob performs binary measurements, with an arbitrary number of settings. We refer to this as the $(3,2,2)$ scenario, where the entries denote the number of Alice's settings, the number of her outcomes, and the number of Bob's outcomes. 

\section{Two outcomes for Bob}\label{sec:binary}
We begin with the case in which all of Bob's measurements are binary, $k_B = 2$. From now on, we use the Collins-Gisin notation~\cite{CG04}, which omits the last outcome of each measurement, since its probability follows from the others by normalisation and no-signalling, and thus describes a behaviour by a minimal set of probabilities. For each setting $y$ of Bob, we collect the probabilities associated with his outcome $b$ in a vector $\mathbf{v}_b^{(y)}$, leaving out the last outcome $a=k_x$ of each of Alice's settings. Analogously, Alice's marginal probabilities $p_A(a|x)$ are collected in the vector $\mathbf{p}_A$, and each deterministic strategy $\lambda=(\lambda_x)_x$ of Alice is described by a vector $\mathbf{d}_\lambda$ whose entries $\delta_{a,\lambda_x}\in \{0,1\}$ indicate whether $\lambda$ outputs $a$ for setting $x$. Explicitly,
\begin{equation}
    \mathbf{v}_b^{(y)}
    :=
    \begin{pmatrix}
        p_B(b|y)\\ \hline
        p(1,b|1,y)\\
        \vdots\\
        p(k_1-1,b|1,y)\\\hline
        \vdots\\\hline
        p(1,b|m_A,y)\\
        \vdots\\
        p(k_{m_A}-1,b|m_A,y)
    \end{pmatrix},
    \qquad
    \mathbf{p}_A
    :=
    \begin{pmatrix}
        1\\\hline
        p_A(1|1)\\
        \vdots\\
        p_A(k_1-1|1)\\\hline
        \vdots\\\hline
        p_A(1|m_A)\\
        \vdots\\
        p_A(k_{m_A}-1|m_A)
    \end{pmatrix},
    \qquad
    \mathbf{d}_\lambda
    :=
    \begin{pmatrix}
        1\\\hline
        \delta_{1,\lambda_1}\\
        \vdots\\
        \delta_{k_1-1,\lambda_1}\\\hline
        \vdots\\\hline
        \delta_{1,\lambda_{m_A}}\\
        \vdots\\
        \delta_{k_{m_A}-1,\lambda_{m_A}}
    \end{pmatrix},
    \label{eq:vectors}
\end{equation} 
where $\mathbf{p}_A=\sum_b\mathbf{v}_b^{(y)}$ for every $y$. The horizontal lines separate the first entry from the blocks associated with each setting of Alice. Since each setting $x$ contributes with $k_x-1$ entries, all three vectors lie in $\mathbb{R}^D$ with $D:=1+\sum_{x=1}^{m_A}(k_x-1)$.

In this representation, the local decomposition~\eqref{eq:local_decomposition_deterministic} simply becomes
\begin{equation}
    \mathbf{v}_b^{(y)}
    =
    \sum_{\lambda\in\Lambda} q_\lambda\,p_B(b|y,\lambda)\,\mathbf{d}_\lambda.
    \label{eq:vector_decomposition}
\end{equation}
Note that the weights $q_\lambda$ are common to all settings and outcomes of Bob, whereas only Bob's response $p_B(b|y,\lambda)$ depends on $y$ and $b$.

Summing Eq.~\eqref{eq:vector_decomposition} over $b$, we obtain the condition
\begin{equation}
    \sum_b\mathbf{v}_b^{(y)}
    = \mathbf{p}_A =
    \sum_{\lambda\in\Lambda} q_\lambda\,\mathbf{d}_\lambda .
    \label{eq:q_marginals}
\end{equation}
Using this new condition, we can consider only the condition with $b=1$ from Eq.~\eqref{eq:vector_decomposition} and omit the one for $b=2$. Indeed, once Eq.~\eqref{eq:q_marginals} holds, the decomposition for $b=2$ is fixed, since $\mathbf{v}_2^{(y)} = \mathbf{p}_A - \mathbf{v}_1^{(y)}$.

The remaining condition has a simple geometric interpretation. For a fixed distribution $q$, the conditions for different settings $y$ decouple, and each of them asks whether the vector $\mathbf{v}_1^{(y)}$ can be written as a combination of the vectors $q_\lambda\mathbf{d}_\lambda$ with coefficients $p_B(1|y,\lambda)\in[0,1]$. The set of all such combinations,
\begin{equation}
    Z(q)
    :=
    \Big\{\sum_{\lambda\in\Lambda} t_\lambda\,q_\lambda\,\mathbf{d}_\lambda \;:\; t_\lambda\in[0,1]\Big\},
    \label{eq:zonotope}
\end{equation}
is the zonotope generated by the vectors $q_\lambda\mathbf{d}_\lambda$~\cite{McMullen71,Ziegler1995}, i.e., the Minkowski sum of the line segments $[\mathbf{0},q_\lambda\mathbf{d}_\lambda]$.

We thus arrive at the central reformulation of locality. A behaviour with binary measurements for Bob is Bell-local if and only if there exists a probability distribution $q=(q_\lambda)_{\lambda\in\Lambda}$ such that
\begin{equation}
    \sum_{\lambda\in\Lambda} q_\lambda\,\mathbf{d}_\lambda=\mathbf{p}_A
    \qquad\text{and}\qquad
    \mathbf{v}_1^{(y)}\in Z(q)
    \quad\text{for every setting } y.
    \label{eq:zonotope_membership}
\end{equation}
Each setting of Bob thus defines a point $\mathbf{v}_1^{(y)}\in\mathbb{R}^D$, and the behaviour is local if and only if the points of all settings lie in a single zonotope $Z(q)$ whose distribution $q$ reproduces Alice's marginals. To see this, note that if all such points lie in the zonotope, Bob has a suitable response function, where the coefficients $t_\lambda$ serve as the conditional probability $p_B(b|y,\lambda)$. At the same time, if one point lies outside of the zonotope, no such conditional probabilities can exist since its existence would imply a composition of the point in terms of $\sum_{\lambda\in\Lambda} t_\lambda\,q_\lambda\,\mathbf{d}_\lambda$, for $t_\lambda\in[0,1]$, and hence the point would lie inside the zonotope.\\ 

\paragraph*{\textbf{(3,2,2) Example.}} 
We now illustrate the construction in the $(3,2,2)$ scenario. Alice has three settings $x\in\{1,2,3\}$, each with outcomes $a\in\{1,2\}$. Since only the outcome $a=1$ is kept for each setting, the vectors have $D=1+3=4$ entries,
\begin{equation}
    \mathbf{v}_1^{(y)}
    =
    \begin{pmatrix}
        p_B(1|y)\\
        p(1,1|1,y)\\
        p(1,1|2,y)\\
        p(1,1|3,y)
    \end{pmatrix},
    \qquad
    \mathbf{p}_A
    =
    \begin{pmatrix}
        1\\
        p_A(1|1)\\
        p_A(1|2)\\
        p_A(1|3)
    \end{pmatrix},
    \qquad
    \mathbf{d}_\lambda
    =
    \begin{pmatrix}
        1\\
        \delta_{1,\lambda_1}\\
        \delta_{1,\lambda_2}\\
        \delta_{1,\lambda_3}
    \end{pmatrix}.
    \label{eq:322_vectors}
\end{equation}
Alice has $2^3=8$ deterministic strategies $\lambda=(\lambda_1,\lambda_2,\lambda_3)\in\{1,2\}^3$.
Leaving aside the first entry, which is always $1$, the vectors $\mathbf d_\lambda$ are the eight vertices $(\delta_{1,\lambda_1},\delta_{1,\lambda_2},\delta_{1,\lambda_3})$ of the unit cube, one for each strategy. In Table~\ref{tab:322_strategies} we list the eight deterministic strategies and their vectors $\mathbf{d}_\lambda$.

\begin{table}[htb]
\centering
\caption{The eight deterministic strategies of Alice in the $(3,2,2)$ scenario and their vectors $\mathbf{d}_\lambda$.} 
\label{tab:322_strategies}
\begin{tabular}{c|cccccccc}
$\lambda$ & $(1,1,1)$ & $(1,1,2)$ & $(1,2,1)$ & $(2,1,1)$ & $(1,2,2)$ & $(2,1,2)$ & $(2,2,1)$ & $(2,2,2)$\\\hline
$\mathbf{d}_\lambda$ &
$\begin{pmatrix}1\\1\\1\\1\end{pmatrix}$ &
$\begin{pmatrix}1\\1\\1\\0\end{pmatrix}$ &
$\begin{pmatrix}1\\1\\0\\1\end{pmatrix}$ &
$\begin{pmatrix}1\\0\\1\\1\end{pmatrix}$ &
$\begin{pmatrix}1\\1\\0\\0\end{pmatrix}$ &
$\begin{pmatrix}1\\0\\1\\0\end{pmatrix}$ &
$\begin{pmatrix}1\\0\\0\\1\end{pmatrix}$ &
$\begin{pmatrix}1\\0\\0\\0\end{pmatrix}$
\end{tabular}
\end{table}

\begin{figure}[htb]
\centering
\begin{minipage}[b]{0.48\textwidth}
  \centering \includegraphics{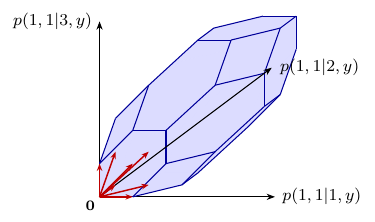}\\[2pt] (a)
\end{minipage}
\begin{minipage}[b]{0.48\textwidth}
  \centering
  \includegraphics{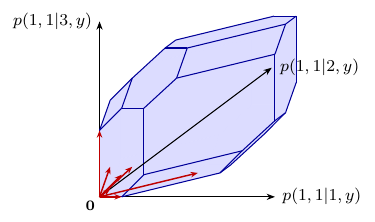}\\[2pt] (b)
\end{minipage}
\caption{The zonotope $Z(q)\subset\mathbb{R}^4$ in the $(3,2,2)$ scenario, projected onto $\mathbb{R}^3$ by omitting its first coordinate, for two distributions with the same marginals $p_A(1|x)=\tfrac12$. (a) The uniform distribution, $q_\lambda=\tfrac18$. (b) The distribution $q'$, with $q'_\lambda=\tfrac14$ for $\lambda=(1,1,2),(2,2,1)$ and $q'_\lambda=\tfrac1{12}$ otherwise. The generators $q_\lambda\mathbf d_\lambda$ (red arrows) have the same directions in both, but different lengths.}
\label{fig:cube_zonotope}
\end{figure}

In this scenario, $Z(q)$ is a four-dimensional zonotope generated by the eight vectors $q_\lambda\mathbf{d}_\lambda$. The distribution $q$, however, is not arbitrary: Eq.~\eqref{eq:q_marginals} fixes four linear combinations of its eight weights, namely the normalisation and Alice's three marginals,
\begin{equation}
    \sum_{\lambda} q_\lambda = 1,
    \qquad
    \sum_{\lambda:\,\lambda_x=1} q_\lambda = p_A(1|x),
    \quad x\in\{1,2,3\}.
    \label{eq:322_marginals}
\end{equation}
The zonotopes compatible with Alice's marginals therefore form a four-parameter family, and the behaviour is local if and only if there exists a member of this family containing the points $\mathbf{v}_1^{(y)}$ of all settings $y$ of Bob.
Figure~\ref{fig:cube_zonotope} shows two members of this family, for the marginals $p_A(1|x)=\tfrac12$.

The reformulation in Eq.~\eqref{eq:zonotope_membership} requires a single zonotope $Z(q)$ to contain the points $\mathbf{v}_1^{(y)}$ of all of Bob's settings, possibly infinitely many, which therefore cannot be tested individually. Instead, we describe $Z(q)$ by its facets, i.e., by linear inequalities $\mathbf{z}\cdot\mathbf{v}\leq h_q(\mathbf{z})$, where $\mathbf{z}$ is the normal vector of a facet and $h_q(\mathbf{z}):=\max_{\mathbf{v}\in Z(q)}\mathbf{z}\cdot\mathbf{v}$ is the largest value attainable in the direction $\mathbf{z}$ by a local model with distribution $q$. For a zonotope, the normal vector of each facet is orthogonal to $D-1$ linearly independent generators~\cite{McMullen71,Ziegler1995}, here the vectors $q_\lambda\mathbf{d}_\lambda$.
Intuitively, a facet has dimension $D-1$, and the edges lying in it are parallel to $D-1$ linearly independent generators. Since the normal to the facet is orthogonal to these edges, it is also orthogonal to those generators. Since $q$ only rescales these generators, leaving their directions $\mathbf{d}_\lambda$ unchanged, the facet normals are, for every $q$, among the finitely many directions orthogonal to $D-1$ linearly independent vectors $\mathbf{d}_\lambda$. 

\paragraph*{\textbf{(3,2,2) Example.}}
In this case, $D-1=3$, so the normals are the directions orthogonal to three linearly independent vectors $\mathbf d_\lambda$. Each of the $\binom{8}{3}=56$ triples of strategies fixes such a normal up to its sign. Counting each normal only once, we obtain 20 distinct pairs $\pm\mathbf z$, so that $\mathcal Z$ contains 40 normals. Table~\ref{tab:322_strategies} lists the eight deterministic strategies and their vectors $\mathbf d_\lambda$, and Table~\ref{tab:322_normals} in Appendix~\ref{app:tables} gives one normal from each pair. As an example, the strategies with $\mathbf d_\lambda=(1,1,1,0)^T$, $(1,0,1,1)^T$ and $(1,0,0,0)^T$ fix the pair $\pm(0,-1,1,-1)^T$.

We collect these directions in the set $\mathcal{Z}$, which is therefore fixed by Alice's scenario alone, independently of $q$ and of any choice of Bob. With one condition for each direction in $\mathcal{Z}$, additional settings of Bob add no new conditions: for each $\mathbf{z}\in\mathcal{Z}$, all settings are accounted for by the single inequality $\sup_y\mathbf{z}\cdot\mathbf{v}_1^{(y)}\leq h_q(\mathbf{z})$. Locality thus reduces to finitely many conditions on $q$.
To make these conditions explicit, we compute $h_q(\mathbf{z})$. For a generic point $\mathbf{v}=\sum_\lambda t_\lambda q_\lambda\mathbf{d}_\lambda$ of $Z(q)$, the scalar product $\mathbf{z}\cdot\mathbf{v}=\sum_\lambda t_\lambda q_\lambda\,(\mathbf{z}\cdot\mathbf{d}_\lambda)$ is a sum of independent terms, one for each strategy $\lambda$. It is maximised by setting $t_\lambda=1$ whenever $\mathbf{z}\cdot\mathbf{d}_\lambda>0$ and $t_\lambda=0$ whenever $\mathbf{z}\cdot\mathbf{d}_\lambda<0$, i.e., by a deterministic response of Bob that outputs $b=1$ exactly for the strategies with $\mathbf{z}\cdot\mathbf{d}_\lambda>0$. Hence
\begin{equation}
    h_q(\mathbf{z})
    =
    \sum_{\lambda\in\Lambda} q_\lambda\,(\mathbf{z}\cdot\mathbf{d}_\lambda)_+,
    \qquad
    (\mathbf{z}\cdot\mathbf{d}_\lambda)_+:=\max\{\mathbf{z}\cdot\mathbf{d}_\lambda,0\}.
    \label{eq:support_function}
\end{equation}
Notice that Bob's responses no longer appear, and $h_q(\mathbf{z})$ is linear in $q$.
Combining Eqs.~\eqref{eq:zonotope_membership} and~\eqref{eq:support_function}, we arrive at the main result of this section: a behaviour with binary outcomes for Bob is Bell-local if and only if there exists a probability distribution $q$ with $\sum_\lambda q_\lambda\mathbf{d}_\lambda=\mathbf{p}_A$ such that
\begin{equation}
    \sup_y\,\mathbf{z}\cdot\mathbf{v}_1^{(y)}
    \leq
    \sum_{\lambda\in\Lambda} q_\lambda\,(\mathbf{z}\cdot\mathbf{d}_\lambda)_+
    \qquad
    \text{for all } \mathbf{z}\in\mathcal{Z}.
    \label{eq:binary_criterion}
\end{equation}
This result holds by construction and extends by continuity in $q$ to distributions with vanishing weights.
Eq.~\eqref{eq:binary_criterion} is a linear program in the weights $q_\lambda$, with one inequality for each direction in $\mathcal{Z}$. Bob's measurements appear only on the left-hand side, whose evaluation for quantum measurements is discussed in Sec.~\ref{sec:quantum}.

\begin{figure}[h!]
\centering
\begin{minipage}[b]{0.48\textwidth}
  \centering \includegraphics{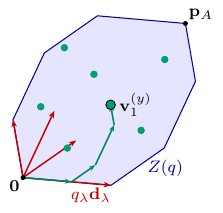}\\[2pt] (a)
\end{minipage}
\begin{minipage}[b]{0.48\textwidth}
  \centering
  \includegraphics{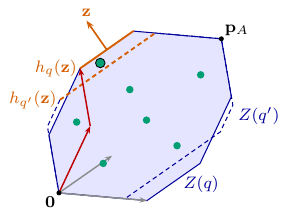}\\[2pt] (b)
\end{minipage}
\caption{Schematic two-dimensional illustration of the zonotope $Z(q)$ of Eq.~\eqref{eq:zonotope}, generated by four vectors $q_\lambda\mathbf d_\lambda$ (red arrows). For every $q$ satisfying Eq.~\eqref{eq:q_marginals}, $Z(q)$ has the vertices $\mathbf 0$ and $\mathbf p_A=\sum_\lambda q_\lambda\mathbf d_\lambda$. (a)~Each setting $y$ of Bob defines a point $\mathbf v_1^{(y)}$ (green dots). In a local model with distribution $q$, this point is the sum of the generators rescaled by Bob's response probabilities $p_B(1|y,\lambda)\in[0,1]$, the coefficients $t_\lambda$ in Eq.~\eqref{eq:zonotope} (green arrows). (b)~A facet of $Z(q)$ (orange) with normal $\mathbf z$, at the largest value $h_q(\mathbf z)$ of $\mathbf z\cdot\mathbf v$ over $Z(q)$, given by Eq.~\eqref{eq:support_function}. This value is attained at the sum of the generators with $\mathbf z\cdot\mathbf d_\lambda>0$ (red arrows). Those with $\mathbf z\cdot\mathbf d_\lambda<0$ would decrease $\mathbf z\cdot\mathbf v$, and one with $\mathbf z\cdot\mathbf d_\lambda=0$, parallel to the facet, would leave it unchanged (grey arrows). The dashed polygon is $Z(q')$ for another distribution $q'$ satisfying Eq.~\eqref{eq:q_marginals}, with its facet of normal $\mathbf z$ dashed in orange. Its generators $q'_\lambda\mathbf d_\lambda$ have the same directions $\mathbf d_\lambda$, fixed by Alice's scenario alone, but different lengths, so its facets have the same normals but different positions. The outlined green point attains $\sup_y\mathbf z\cdot\mathbf v_1^{(y)}$, which depends only on Bob's measurements, not on $q$. It lies within the facet of $Z(q)$ but beyond that of $Z(q')$, so $q'$ violates the condition in Eq.~\eqref{eq:binary_criterion} for this $\mathbf z$. By contrast, all of Bob's points lie in $Z(q)$, so $q$ satisfies Eq.~\eqref{eq:binary_criterion} for every $\mathbf z\in\mathcal Z$, and the points are compatible with a local model.} 
\label{fig:facets}
\end{figure}

Fig.~\ref{fig:facets} summarises the construction of this section in a schematic two-dimensional example. The settings of Bob are represented by the points $\mathbf v_1^{(y)}$ (green dots in Fig.~\ref{fig:facets}(a)), and proving that the behaviour is local means, by Eq.~\eqref{eq:zonotope_membership}, showing that they all lie in a single zonotope $Z(q)$ whose distribution $q$ reproduces Alice's marginals. The normals of the facets of $Z(q)$ depend only on the directions $\mathbf d_\lambda$ of its generators, and thus only on Alice's scenario, whereas their positions depend linearly on $q$. Geometrically, Eq.~\eqref{eq:support_function} means that a facet with normal $\mathbf z$ lies at the value $h_q(\mathbf z)$ reached by adding, starting from the origin, every generator with a positive component along $\mathbf z$ (Fig.~\ref{fig:facets}(b)). Locality thus amounts to finding a distribution $q$ for which, in every direction $\mathbf z\in\mathcal Z$, $Z(q)$ reaches at least as far as the farthest of Bob's points.

\section{Two explicit examples}\label{sec:examples}
\subsection{A local example}
We now present a concrete example, in which we test whether a given behaviour is local. With this example, we also want to point out that Eq.~\eqref{eq:binary_criterion} applies when Bob's settings are fixed, as for the correlations observed in a Bell experiment, so that it can be used instead of the usual test of membership in the local polytope. Indeed, in this case the points $\mathbf v_1^{(y)}$ are given, instead of being obtained by optimising over all measurements of Bob, and locality only requires $Z(q)$ to contain them. In the $(3,2,2)$ scenario with four settings of Bob, for instance, the local polytope already has $2^3\cdot2^4=128$ vertices, one for each pair of deterministic strategies of Alice and Bob, whereas Eq.~\eqref{eq:binary_criterion} uses only 40 conditions on the 8 weights $q_\lambda$, whatever the number of Bob's settings.

Consider the no-signalling correlations in Table~\ref{tab:example}, in which Alice has three binary settings and Bob has four binary settings, i.e., the $(3,2,2)$ scenario with four settings of Bob.

\begin{table}[htb]
\centering
\caption{Probabilities $p(a,b|x,y)$ of a behaviour in which Alice has three binary settings $x$ (rows) and Bob has four binary settings $y$ (columns).}
\label{tab:example}
\begin{tabular}{cc|cc|cc|cc|cc}
 & & \multicolumn{2}{c|}{$y=1$} & \multicolumn{2}{c|}{$y=2$} & \multicolumn{2}{c|}{$y=3$} & \multicolumn{2}{c}{$y=4$}\\
$x$ & $a$ & $b=1$ & $b=2$ & $b=1$ & $b=2$ & $b=1$ & $b=2$ & $b=1$ & $b=2$\\ \hline
1 & 1 & 0.5 & 0.0 & 0.2 & 0.3 & 0.1 & 0.4 & 0.3 & 0.2\\
  & 2 & 0.0 & 0.5 & 0.3 & 0.2 & 0.4 & 0.1 & 0.1 & 0.4\\ \hline
2 & 1 & 0.3 & 0.2 & 0.3 & 0.2 & 0.3 & 0.2 & 0.1 & 0.4\\
  & 2 & 0.2 & 0.3 & 0.2 & 0.3 & 0.2 & 0.3 & 0.3 & 0.2\\ \hline
3 & 1 & 0.4 & 0.2 & 0.3 & 0.3 & 0.1 & 0.5 & 0.4 & 0.2\\
  & 2 & 0.1 & 0.3 & 0.2 & 0.2 & 0.4 & 0.0 & 0.0 & 0.4
\end{tabular}
\end{table}
In this example, Alice's marginals are $p_A(1|1)=p_A(1|2)=0.5$ and $p_A(1|3)=0.6$. In the Collins--Gisin notation of Eq.~\eqref{eq:322_vectors}, we keep Bob's outcome $b=1$ and Alice's outcome $a=1$ for each of her settings, and omit the last ones, $b=2$ and $a=2$. The settings of Bob thus define the points
\begin{equation}
    \mathbf v_1^{(1)}=\begin{pmatrix}0.5\\0.5\\0.3\\0.4\end{pmatrix},\quad
    \mathbf v_1^{(2)}=\begin{pmatrix}0.5\\0.2\\0.3\\0.3\end{pmatrix},\quad
    \mathbf v_1^{(3)}=\begin{pmatrix}0.5\\0.1\\0.3\\0.1\end{pmatrix},\quad
    \mathbf v_1^{(4)}=\begin{pmatrix}0.4\\0.3\\0.1\\0.4\end{pmatrix},
    \label{eq:example_points}
\end{equation}
which, together with Alice's marginals, uniquely determine all probabilities in Table~\ref{tab:example}. To test whether this behaviour is local, we need to check whether there exists a zonotope $Z(q)$ that reproduces Alice's marginals and contains these four points. Solving the linear program of Eq.~\eqref{eq:binary_criterion}, we find that such a zonotope exists, so that the behaviour is local. A possible solution is given in Table~\ref{tab:example_model}.

\begin{table}[htb]
\centering
\caption{Local model for the behaviour in Table~\ref{tab:example}. Each row is a deterministic strategy $\lambda$ of Alice, with its weight $q_\lambda$. Since the strategies $(2,1,1)$ and $(1,2,2)$ have $q_\lambda=0$ they are omitted. Each column gives, for a setting $y$ of Bob, the probability $p_B(1|y,\lambda)$ that he outputs $b=1$ when Alice's strategy is $\lambda$.}
\label{tab:example_model}
\begin{tabular}{c|c|cccc}
$\lambda$ & $q_\lambda$ & \multicolumn{4}{c}{$p_B(1|y,\lambda)$}\\
 & & $y=1$ & $y=2$ & $y=3$ & $y=4$\\ \hline
$(1,1,1)$ & 0.2 & 1 & 1/2 & 0   & 1/2\\
$(1,1,2)$ & 0.1 & 1 & 0   & 1   & 0\\
$(1,2,1)$ & 0.2 & 1 & 1/2 & 0   & 1\\
$(2,1,2)$ & 0.2 & 0 & 1   & 1   & 0\\
$(2,2,1)$ & 0.2 & 0 & 1/2 & 1/2 & 1/2\\
$(2,2,2)$ & 0.1 & 0 & 0   & 1   & 0
\end{tabular}
\end{table}

The zonotope $Z(q)$ contains the four points if Bob has, for every setting $y$, responses $p_B(1|y,\lambda)\in[0,1]$ that decompose $\mathbf v_1^{(y)}$ as in Eq.~\eqref{eq:vector_decomposition}, i.e., $\mathbf v_1^{(y)}=\sum_\lambda q_\lambda\,p_B(1|y,\lambda)\,\mathbf d_\lambda$, with the same distribution $q$ for all four points. Table~\ref{tab:example_model} gives one such distribution, with corresponding responses, among the possible ones. The decomposition of the point of setting $y$ is obtained by multiplying the vector $\mathbf d_\lambda$ of each strategy $\lambda$, given in Table~\ref{tab:322_strategies}, by its weight $q_\lambda$ and by its entry in column $y$ of Table~\ref{tab:example_model}, and summing over the strategies. For $y=1$, for instance, Bob always outputs $b=1$ when Alice's strategy is $(1,1,1)$, $(1,1,2)$ or $(1,2,1)$, so that
\begin{equation}
    \mathbf v_1^{(1)}
    =
    0.2\begin{pmatrix}1\\1\\1\\1\end{pmatrix}
    +0.1\begin{pmatrix}1\\1\\1\\0\end{pmatrix}
    +0.2\begin{pmatrix}1\\1\\0\\1\end{pmatrix}.
\end{equation}
Notice that, in general, neither the distribution $q$ nor Bob's responses are unique.

\subsection{A nonlocal example}
Consider now a variation of this behaviour, given in Table~\ref{tab:example_nonlocal}, in which we modify only the probabilities of Alice's setting $x=1$ and Bob's setting $y=3$, keeping all marginals unchanged. 

\begin{table}[htb]
\centering
\caption{The behaviour of Table~\ref{tab:example}, with the probabilities of $x=1$ and $y=3$ modified (bold). All marginals are unchanged.}
\label{tab:example_nonlocal}
\begin{tabular}{cc|cc|cc|cc|cc}
 & & \multicolumn{2}{c|}{$y=1$} & \multicolumn{2}{c|}{$y=2$} & \multicolumn{2}{c|}{$y=3$} & \multicolumn{2}{c}{$y=4$}\\
$x$ & $a$ & $b=1$ & $b=2$ & $b=1$ & $b=2$ & $b=1$ & $b=2$ & $b=1$ & $b=2$\\ \hline
1 & 1 & 0.5 & 0.0 & 0.2 & 0.3 & \textbf{0.0} & \textbf{0.5} & 0.3 & 0.2\\
  & 2 & 0.0 & 0.5 & 0.3 & 0.2 & \textbf{0.5} & \textbf{0.0} & 0.1 & 0.4\\ \hline
2 & 1 & 0.3 & 0.2 & 0.3 & 0.2 & 0.3 & 0.2 & 0.1 & 0.4\\
  & 2 & 0.2 & 0.3 & 0.2 & 0.3 & 0.2 & 0.3 & 0.3 & 0.2\\ \hline
3 & 1 & 0.4 & 0.2 & 0.3 & 0.3 & 0.1 & 0.5 & 0.4 & 0.2\\
  & 2 & 0.1 & 0.3 & 0.2 & 0.2 & 0.4 & 0.0 & 0.0 & 0.4
\end{tabular}
\end{table}

In the Collins--Gisin notation, only the entry $p(1,1|1,3)$ of $\mathbf v_1^{(3)}$ changes, from $0.1$ to $0$, so that
\begin{equation}
    \mathbf v_1^{(3)}=\begin{pmatrix}0.5\\0\\0.3\\0.1\end{pmatrix},
\end{equation}
while the other three points are as in Eq.~\eqref{eq:example_points}.
This behaviour is nonlocal, and we prove it by showing that two conditions of Eq.~\eqref{eq:binary_criterion} cannot be satisfied by the same distribution $q$. Each normal $\mathbf z$ in Table~\ref{tab:322_normals} gives one condition, whose left-hand side, $\max_y\mathbf z\cdot\mathbf v_1^{(y)}$, is computed from the behaviour, and whose right-hand side, $h_q(\mathbf z)=\sum_{\lambda\in\Lambda}q_\lambda\,(\mathbf z\cdot\mathbf d_\lambda)_+$ from Eq.~\eqref{eq:support_function}, depends on the unknown distribution $q$. We take the normals $\mathbf z=(-1,1,1,0)^T$ and $\mathbf z'=(0,-1,1,0)^T$, the latter being minus a row of Table~\ref{tab:322_normals}. For each strategy $\lambda$, their scalar products with the vectors $\mathbf d_\lambda$ of Table~\ref{tab:322_strategies} are
\begin{equation}
    \mathbf z\cdot\mathbf d_\lambda=\delta_{1,\lambda_1}+\delta_{1,\lambda_2}-1,\qquad
    \mathbf z'\cdot\mathbf d_\lambda=\delta_{1,\lambda_2}-\delta_{1,\lambda_1},
\end{equation}
which are positive, and equal to $1$, only for the strategies with $\lambda_1=\lambda_2=1$ and with $\lambda_1=2$, $\lambda_2=1$, respectively. Hence,
\begin{equation}
    h_q(\mathbf z)=q(\lambda_1=1,\lambda_2=1),\qquad h_q(\mathbf z')=q(\lambda_1=2,\lambda_2=1).
\end{equation}
The left-hand sides are computed from the behaviour in Table~\ref{tab:example_nonlocal} as
\begin{align}
    \max_y\mathbf z\cdot\mathbf v_1^{(y)}&=\max_y\big[p(1,1|1,y)+p(1,1|2,y)-p_B(1|y)\big]=0.3,\\
    \max_y\mathbf z'\cdot\mathbf v_1^{(y)}&=\max_y\big[p(1,1|2,y)-p(1,1|1,y)\big]=0.3,
\end{align}
attained for $y=1$ and $y=3$, respectively.
If the behaviour was local, there would be a distribution $q$ with
\begin{equation}
    q(\lambda_1=1,\lambda_2=1)\ge0.3,\qquad q(\lambda_1=2,\lambda_2=1)\ge0.3,\qquad
    q(\lambda_1=1,\lambda_2=1)+q(\lambda_1=2,\lambda_2=1)=p_A(1|2)=0.5,
\end{equation}
where the last condition is the constraint over Alice's marginal, Eq.~\eqref{eq:322_marginals}, for $x=2$. The first two conditions require the sum of the two weights to be at least $0.6$, which contradicts the third. Hence, no such distribution exists, and the behaviour is nonlocal. 
Before inserting the values of Table~\ref{tab:example_nonlocal}, the first two conditions, for $y=1$ and $y=3$, read $q(\lambda_1=1,\lambda_2=1)\ge p(1,1|1,1)+p(1,1|2,1)-p_B(1|1)$ and $q(\lambda_1=2,\lambda_2=1)\ge p(1,1|2,3)-p(1,1|1,3)$. Adding them, the sum of the two weights on the left becomes $p_A(1|2)$ by the third condition, so that $q$ no longer appears, and we obtain the Bell inequality certifying the nonlocality,
\begin{equation}
    p(1,1|1,1)+p(1,1|2,1)+p(1,1|2,3)-p(1,1|1,3)-p_A(1|2)-p_B(1|1)\le0,
\end{equation}
which every local behaviour satisfies, and which the behaviour in Table~\ref{tab:example_nonlocal} violates by $0.1$. This is the CHSH inequality~\cite{CHSH69} in the Collins--Gisin notation~\cite{CH74,CG04}, for Alice's settings $x=1,2$ and Bob's settings $y=1,3$. In general, such a set of incompatible conditions, and the corresponding Bell inequality, are found by the dual linear program, which here selects exactly these two conditions.

\section{Arbitrary number of outcomes for Bob}\label{sec:general}
\begin{figure}[htb]
\centering
\begin{minipage}[b]{0.48\textwidth}
  \centering \includegraphics{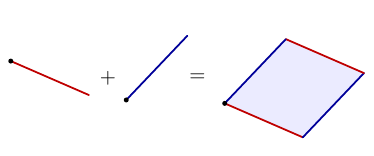}\\[2pt] (a)
\end{minipage}
\begin{minipage}[b]{0.48\textwidth}
  \centering
  \includegraphics{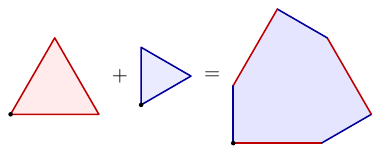}\\[2pt] (b)
\end{minipage}
\caption{ Schematic construction, in two dimensions, of the set of local behaviours for a fixed distribution $q$. (a) For binary measurements of Bob, each strategy contributes a segment, and their Minkowski sum is a zonotope. (b) For $k_B$ outcomes, each strategy contributes a simplex, here a triangle for $k_B=3$, and their Minkowski sum is the polytope $P(q)$. In both cases, all summands share the vertex at the origin (black dot), corresponding to the last outcome of Bob, and each edge of the sum is parallel to an edge of one of the summands, as indicated by the colours. Unlike the zonotope, $P(q)$ is in general not centrally symmetric.}
\label{fig:minkowski}
\end{figure}

The construction of Sec.~\ref{sec:binary} generalises directly to the case where Bob's measurements have an arbitrary number $k_B$ of outcomes, $b\in\{1,\ldots,k_B\}$: all steps carry over, and only the zonotope is replaced by a more general polytope. In this case Bob's response to a strategy $\lambda$ is a probability distribution $p_B(b|y,\lambda)$ over $k_B$ outcomes rather than a single probability. The decomposition in Eq.~\eqref{eq:vector_decomposition} holds for each outcome, and summing over $b$ again yields the marginal condition in Eq.~\eqref{eq:q_marginals}. As in the binary case, we omit Bob's last outcome $k_B$, whose vector is fixed by the others, $\mathbf{v}_{k_B}^{(y)}=\mathbf{p}_A-\sum_{b<k_B}\mathbf{v}_b^{(y)}$, and collect the remaining ones in the tuple $\mathbf{V}^{(y)}:=(\mathbf{v}_1^{(y)},\ldots,\mathbf{v}_{k_B-1}^{(y)})$. For a fixed distribution $q$, the tuples that a local model can produce form the polytope
\begin{equation}
    P(q)
    :=
    \Big\{\Big(\sum_{\lambda\in\Lambda} t_\lambda^{1}\,q_\lambda\,\mathbf{d}_\lambda,\ \ldots,\ \sum_{\lambda\in\Lambda} t_\lambda^{k_B-1}\,q_\lambda\,\mathbf{d}_\lambda\Big)
    \;:\;
    t_\lambda^b\geq0,\ \sum_{b=1}^{k_B-1} t_\lambda^b\leq1\Big\},
    \label{eq:simplex_sum}
\end{equation}
where $t_\lambda^b$ plays the role of $p_B(b|y,\lambda)$, and the probability of the omitted outcome, $p_B(k_B|y,\lambda)=1-\sum_b t_\lambda^b$, is fixed by normalisation. For each strategy $\lambda$, these responses range over a simplex: its vertices correspond to Bob giving a fixed outcome whenever Alice's strategy is $\lambda$, its edges to mixtures of the two outcomes at their endpoints, and so on, up to mixtures of all outcomes in its interior. The polytope $P(q)$ is thus the Minkowski sum of $|\Lambda|$ simplices~\cite{GritzmannSturmfels93,Postnikov09, agnarsson2006minkowskisumssimplices}, one for each strategy, scaled by $q_\lambda$. In the binary case, these simplices reduce to the segments that generate the zonotope (Fig.~\ref{fig:minkowski}). A behaviour is therefore Bell-local if and only if there exists a distribution $q$ satisfying Eq.~\eqref{eq:q_marginals} such that $\mathbf{V}^{(y)}\in P(q)$ for every setting $y$.

As in the binary case, we describe $P(q)$ by its facets, whose normals are now tuples $\boldsymbol\zeta=(\mathbf z_1,\ldots,\mathbf z_{k_B-1})$ with $\mathbf z_b\in\mathbb R^D$. We write $\boldsymbol\zeta\cdot V:=\sum_{b=1}^{k_B-1}\mathbf z_b\cdot\mathbf v_b$, regarding $\boldsymbol\zeta$ and $V$ as vectors in $\mathbb R^{(k_B-1)D}$, and $h_q(\boldsymbol\zeta):=\max_{V\in P(q)}\boldsymbol\zeta\cdot V$ is the largest value attainable in the direction $\boldsymbol\zeta$ by a local model with distribution $q$. For a point of $P(q)$,
\begin{equation}\label{eq:zeta_V}
    \sum_{b=1}^{k_B-1}\mathbf{z}_b\cdot\mathbf{v}_b
    =
    \sum_{\lambda\in\Lambda} q_\lambda\sum_{b=1}^{k_B-1} t_\lambda^b\,(\mathbf{z}_b\cdot\mathbf{d}_\lambda).
\end{equation}
For each strategy $\lambda$, the inner sum is linear in the responses $t_\lambda^b$ and it is therefore maximised at a vertex of their simplex: either Bob outputs the omitted outcome $k_B$, i.e., $t_\lambda^b=0$ for all $b$, giving the value $0$, or he outputs a single outcome $b<k_B$, giving $\mathbf{z}_b\cdot\mathbf{d}_\lambda$. Hence
\begin{equation}
    h_q(\boldsymbol{\zeta})
    =
    \sum_{\lambda\in\Lambda} q_\lambda\,\max\{0,\mathbf{z}_1\cdot\mathbf{d}_\lambda,\ldots,\mathbf{z}_{k_B-1}\cdot\mathbf{d}_\lambda\},
    \label{eq:support_function_general}
\end{equation}
which for $k_B=2$ reduces to Eq.~\eqref{eq:support_function}. As in the binary case, where each facet of the zonotope is spanned by generators, each facet of $P(q)$ is spanned by edges of the simplices~\cite{GritzmannSturmfels93,Fukuda04,FukudaWeibel07} (Fig.~\ref{fig:minkowski}). Unlike for the zonotope, however, a vector $\hat{\boldsymbol\zeta}$ orthogonal to $(k_B-1)D-1$ linearly independent edges is not necessarily a facet normal, because the inequality $\hat{\boldsymbol\zeta}\cdot V\le h_q(\hat{\boldsymbol\zeta})$ is not necessarily tight on these edges. An edge of the simplex of $\lambda$ is orthogonal to $\hat{\boldsymbol\zeta}$ when its two outcomes give the same value in the direction $\hat{\boldsymbol\zeta}$, but a third outcome can give a larger one. In that case, $\hat{\boldsymbol\zeta}\cdot V<h_q(\hat{\boldsymbol\zeta})$ whenever Bob's response to $\lambda$ is a mixture of those two outcomes. Similarly to the previous case, changing $q$ only rescales the simplices, which changes neither the directions of their edges nor which outcomes give the largest value in a given direction. The facet normals therefore depend only on the vectors $\mathbf d_\lambda$ and on the number $k_B$ of Bob's outcomes, which fixes the number of components of $\boldsymbol\zeta$, and neither on $q$ nor on the measurements that Bob may perform.
They form a set $\mathcal Z_{k_B}$, which is finite, since every facet normal is orthogonal to $(k_B-1)D-1$ linearly independent edges, out of the $|\Lambda|\binom{k_B}{2}$ edges of the simplices. The number of combinations of $(k_B-1)D-1$ edges is thus, up to a factor two given by the sign of the vector, an upper bound on the number of normals. This bound is very loose though: for example, in the $(3,2,4)$ scenario of Sec.~\ref{sec:pauli}, there are $\binom{|\Lambda|\binom{k_B}{2}}{(k_B-1)D-1}=\binom{48}{11}\approx2.3\times10^{10}$ combinations, many of which contain linearly dependent edges and thus fix no direction, fix the same direction as other combinations, or fix a direction that is not a facet normal. In Appendix~\ref{app:enumeration}, we obtain the normals instead from the extreme rays of a polyhedral cone, which can be enumerated exactly, and find only 508 of them in this scenario.
Combining Eqs.~\eqref{eq:q_marginals} and~\eqref{eq:support_function_general}, we obtain the generalisation of Eq.~\eqref{eq:binary_criterion}: a behaviour with $k_B$ outcomes for Bob is Bell-local if and only if there exists a probability distribution $q$ with $\sum_\lambda q_\lambda\mathbf{d}_\lambda=\mathbf{p}_A$ such that
\begin{equation}
    \sup_y\,\sum_{b=1}^{k_B-1}\mathbf{z}_b\cdot\mathbf{v}_b^{(y)}
    \leq
    \sum_{\lambda\in\Lambda} q_\lambda\,\max\{0,\mathbf{z}_1\cdot\mathbf{d}_\lambda,\ldots,\mathbf{z}_{k_B-1}\cdot\mathbf{d}_\lambda\}
    \qquad
    \text{for all } \boldsymbol\zeta=(\mathbf z_1,\ldots,\mathbf z_{k_B-1})\in\mathcal Z_{k_B}.
    \label{eq:general_criterion}
\end{equation}
As Eq.~\eqref{eq:binary_criterion}, this result holds by construction and extends by continuity in $q$ to distributions with vanishing weights.

In practice, the list $\mathcal{Z}_{k_B}$ can be shortened considerably, since many of its normals only reproduce conditions for measurements with fewer outcomes. 
Consider a normal with two equal components, for example $\mathbf{z}_1=\mathbf{z}_2$. In this case, the sum on the left-hand side of Eq.~\eqref{eq:general_criterion} becomes $\mathbf{z}_1\cdot(\mathbf{v}_1^{(y)}+\mathbf{v}_2^{(y)})+\sum_{b=3}^{k_B-1}\mathbf{z}_b\cdot\mathbf{v}_b^{(y)}$, so that the condition depends on $\mathbf{v}_1^{(y)}$ and $\mathbf{v}_2^{(y)}$ only through their sum, the probability vector of the event ``outcome 1 or 2''. Since a repeated value does not change the maximum on the right-hand side, the condition coincides with the one for the measurement with $k_B-1$ outcomes in which outcomes 1 and 2 are merged.
The same holds if a component vanishes, $\mathbf{z}_b=0$, which merges outcome $b$ with the omitted outcome $k_B$. Likewise, relabelling Bob's outcomes maps each normal to another normal, whose condition is the original one applied to the relabelled measurement. If the set of Bob's measurements is closed under merging and relabelling outcomes, which is the case for quantum measurements, it is sufficient to keep, for each number of outcomes $k \le k_B$, the normals whose components are nonzero and pairwise distinct, and only one normal from each set related by relabelling.

\section{Fixed quantum measurements of Alice}\label{sec:quantum}
Up to here, we have only used the fact that the correlations are no-signalling, so that Eq.~\eqref{eq:binary_criterion} and~\eqref{eq:general_criterion} hold for all no-signalling correlations. We now consider the scenario that motivates this work: Alice and Bob share a fixed state $\rho$ on $\mathcal H_A\otimes\mathcal H_B$, where Alice's system has dimension $d_A$, $\mathcal H_A=\mathbb C^{d_A}$, and similar for Bob. Alice performs fixed quantum measurements, described by positive operator-valued measures (POVMs) $\{M_{a|x}\}_a$ on $\mathcal H_A$, with $M_{a|x}\ge0$ and $\sum_aM_{a|x}=\mathds 1$, and each setting $y$ of Bob corresponds to a POVM $\{N_{b|y}\}_b$ on $\mathcal H_B$, so that $p(a,b|x,y)=\mathrm{Tr}[\rho\,(M_{a|x}\otimes N_{b|y})]$. Alice's measurements prepare on Bob's side the unnormalised conditional states $\rho_{a|x}:=\mathrm{Tr}_A[\rho\,(M_{a|x}\otimes\mathds 1)]$, whose sum over $a$ is Bob's reduced state $\rho_B:=\mathrm{Tr}_A[\rho]$, so that $p(a,b|x,y)=\mathrm{Tr}[N_{b|y}\rho_{a|x}]$ and $p_B(b|y)=\mathrm{Tr}[N_{b|y}\rho_B]$. In this form, only Bob's POVM elements change with his settings, so that the supremum over $y$ in Eq.~\eqref{eq:binary_criterion} and~\eqref{eq:general_criterion} becomes an optimisation over POVMs with the fixed operators $\rho_{a|x}$ and $\rho_B$.

To express the left-hand side of Eq.~\eqref{eq:general_criterion} through $\rho_{a|x}$ and $\rho_B$, we collect them in the vector $\mathbf S$, ordered like the entries of $\mathbf{v}_b^{(y)}$, so that $\mathbf{v}_b^{(y)}=\mathrm{Tr}[N_{b|y}\mathbf S]$, with the trace taken entry by entry. For each component $\mathbf{z}_b$ of a facet normal $\boldsymbol{\zeta}\in\mathcal{Z}_{k_B}$, linearity of the trace then gives
\begin{equation}
    \mathbf z_b\cdot\mathbf v_b^{(y)}=\mathbf z_b\cdot\mathrm{Tr}[N_{b|y}\mathbf S]=\mathrm{Tr}[N_{b|y}X_b],\qquad X_b:=\mathbf z_b\cdot\mathbf S,
    \qquad
    \mathbf S
    :=
    \begin{pmatrix}
        \rho_B\\ \hline
        \rho_{1|1}\\
        \vdots\\
        \rho_{k_1-1|1}\\\hline
        \vdots\\\hline
        \rho_{1|m_A}\\
        \vdots\\
        \rho_{k_{m_A}-1|m_A}
    \end{pmatrix}.
    \label{eq:operators}
\end{equation}
Summing Eq.~\eqref{eq:operators} over $b<k_B$ and letting Bob's settings run over all POVMs, we obtain
\begin{equation}
    \sup_y\sum_{b=1}^{k_B-1}\mathbf{z}_b\cdot\mathbf{v}_b^{(y)}
    =
    \max\Big\{\sum_{b=1}^{k_B-1}\mathrm{Tr}[N_bX_b] : N_b\geq0,\ \sum_{b=1}^{k_B}N_b=\mathds{1}\Big\}
    =:
    \Omega(\boldsymbol{\zeta}).
    \label{eq:bob_general}
\end{equation}
For each normal $\boldsymbol\zeta$, $\Omega(\boldsymbol\zeta)$ is thus how far Bob can push his point in the direction $\boldsymbol\zeta$ by choosing his measurement, for the given state and measurements of Alice. Locality requires $P(q)$ to reach at least as far in every direction $\boldsymbol\zeta\in\mathcal Z_{k_B}$, and since $\Omega(\boldsymbol\zeta)$ does not depend on $q$, it is computed once for each normal, before solving the linear program in $q$.
For binary measurements, $k_B=2$, the semidefinite program in Eq.~\eqref{eq:bob_general} has a closed-form solution. Indeed, in this case, a facet normal $\boldsymbol\zeta$ reduces to the single vector $\mathbf z\in\mathcal Z$, and $X_1=\mathbf z\cdot\mathbf S$. Every POVM element $N_1$ then satisfies $\mathrm{Tr}[N_1X_1]\le\mathrm{Tr}[N_1(X_1)_+]\le\mathrm{Tr}[(X_1)_+]$, where $X_+$ denotes the positive part of $X$, obtained by setting its negative eigenvalues to zero. Both inequalities become equalities when $N_1$ is the projector onto the positive eigenspace of $X_1$, hence $\Omega(\boldsymbol\zeta)=\mathrm{Tr}[(X_1)_+]$.

So far, we left the number $k_B$ of Bob's outcomes as a free parameter. For a pure state, Bob's measurements effectively act on a space of dimension at most $d_A$, on which every POVM is a convex combination of POVMs with at most $d_A^2$ outcomes~\cite{D_Ariano_2005}, so that it suffices to consider $k_B\leq d_A^2$. Thus, if we consider a fixed pure state $\rho$ and Alice's measurements $\{M_{a|x}\}$, the resulting correlations are Bell-local for all measurements of Bob if and only if there exists a probability distribution $q$ with $\sum_\lambda q_\lambda\mathbf{d}_\lambda=\mathbf{p}_A$ such that
\begin{equation}
    \Omega(\boldsymbol\zeta)\le\sum_{\lambda\in\Lambda}q_\lambda\max\{0,\mathbf z_1\cdot\mathbf d_\lambda,\ldots,\mathbf z_{d_A^2-1}\cdot\mathbf d_\lambda\}\quad\text{for all }\boldsymbol\zeta=(\mathbf z_1,\ldots,\mathbf z_{d_A^2-1})\in\mathcal Z_{d_A^2}.
    \label{eq:quantum_criterion}
\end{equation}

Eq.~\eqref{eq:quantum_criterion} also shows that finitely many measurements of Bob always suffice to reveal nonlocality. Each condition in Eq.~\eqref{eq:quantum_criterion} is a linear inequality in $q$ and involves a single POVM of Bob, the one attaining $\Omega(\boldsymbol\zeta)$. Since the vector equation $\sum_\lambda q_\lambda\mathbf d_\lambda=\mathbf p_A$ consists of $D$ independent linear equations, the distribution $q$ over the $|\Lambda|$ deterministic strategies of Alice has $n=|\Lambda|-D$ free parameters. If the conditions together with $q_\lambda\ge0$ have no solution, already at most $n+1$ of these inequalities have none~\cite{Helly1923}, and the POVMs of Bob involved in them give nonlocal correlations. Hence, in any scenario, at most $|\Lambda|-D+1$ settings of Bob suffice (which is also shown in the recent preprint~\cite{ZambriniGisin2026}); for two binary measurements of Alice, these are the two settings of the CHSH inequality. For a given state, the solution of the dual linear program identifies such settings, together with the violated Bell inequality.

\section{Three noisy Pauli measurements}\label{sec:pauli}
As an application, we show that up to the critical visibility $1/\sqrt{2}$, three noisy Pauli measurements cannot lead to Bell nonlocality, solving an open problem on the relation between measurement incompatibility and nonlocality~\cite{QVB14,QBHB16,BV18,HQB18, Plavala25}. While we study the Pauli case, since it is the most natural, our method can be generally used to tackle the problem for any other set of measurements. Alice measures the three Pauli observables with white noise,
\begin{equation}
    M_{1|x}=\frac{\mathds{1}+\eta\,\sigma_x}{2},
    \qquad
    M_{2|x}=\mathds{1}-M_{1|x},
    \qquad
    x=1,2,3,
    \label{eq:noisy_paulis}
\end{equation}
where $\sigma_1,\sigma_2,\sigma_3$ are the Pauli matrices and $\eta\in[0,1]$ is the visibility. Any two of these measurements are jointly measurable if and only if $\eta\leq1/\sqrt{2}$, and all three if and only if $\eta\leq1/\sqrt{3}$~\cite{Busch86, HRS08, GrinkoUola25}. Hence, the three measurements cannot lead to Bell nonlocality for $\eta\leq1/\sqrt{3}$. For $\eta>1/\sqrt{2}$, it is known~\cite{WPGF09} that any two of them lead to a violation of the CHSH inequality~\cite{CHSH69} on a maximally entangled state. In the intermediate range, the three measurements are incompatible, although any two of them are jointly measurable. There, Quintino et al. found no violation of the known tight Bell inequalities with up to five settings of Bob~\cite{QVB14}. We show that for all $\eta\leq1/\sqrt{2}$ the correlations are Bell-local for every state and every measurement of Bob, the bound is therefore tight.

In this scenario Alice measures a qubit, $d_A=2$, and to prove locality using Eq.~\eqref{eq:quantum_criterion} we need the normals of the $(3,2,4)$ scenario, i.e., three binary settings of Alice and four outcomes of Bob. Since a measurement with fewer outcomes is a four-outcome measurement in which some outcomes never occur, the conditions for two and three outcomes also apply here, and we start from the binary ones, i.e., from our example $(3,2,2)$. Of its 40 normals, 12 give the positivity conditions $p(a,b|x,y)\geq0$, which hold for every behaviour. The others divide into conditions involving only two of Alice's settings, which we call pair conditions, and conditions involving all three, which we call triple conditions. They read
\begin{align}
    q(\lambda_x=a,\lambda_{x'}=a')
    &\geq
    p(a,b|x,y)+p(a',b|x',y)-p_B(b|y),
    \label{eq:pair}\\
    q(\lambda_1=a_1,\lambda_2=a_2,\lambda_3=a_3)
    &\geq
    \sum_{x=1}^{3}p(a_x,b|x,y)-2\,p_B(b|y),
    \label{eq:triple}
\end{align}
for all settings $x<x'$ and outcomes $a,a',a_1,a_2,a_3,b\in\{1,2\}$, where $q(\lambda_x=a,\lambda_{x'}=a')$ is the total weight of the strategies with $\lambda_x=a$ and $\lambda_{x'}=a'$, and similarly for three settings. We derive them from the normals obtained in Appendix~\ref{app:enumeration} and listed in the tables of Appendix~\ref{app:tables}, where $\mathbf z=(-1,1,1,0)^{\mathsf T}$ and $(-2,1,1,1)^{\mathsf T}$ give the pair and triple conditions with all outcomes equal to 1. Since $p(2,b|x,y)=p_B(b|y)-p(1,b|x,y)$, changing Alice's outcome for a setting $x$ from 1 to 2 flips the sign of the entry of $\mathbf z$ for this setting and adds 1 to its first entry, while changing $b$ flips the sign of the whole normal. For instance, $a=1$ and $a'=2$, for $x=1$ and $x'=2$, give $\mathbf z=(0,1,-1,0)^{\mathsf T}$, and $(a_1,a_2,a_3)=(1,2,2)$ gives $(0,1,-1,-1)^{\mathsf T}$, both rows of Table~\ref{tab:322_normals}.

For three outcomes of Bob, a single new family of conditions appears. Unlike the pair and triple conditions, which bound the weights of strategies from below, the new conditions bound them from above. They read
\begin{equation}
    q(\lambda_1=a_1,\lambda_2=a_2,\lambda_3=a_3)
    \leq
    \sum_{x=1}^{3}p\big(a_x,\pi(x)\big|x,y\big),
    \label{eq:upper}
\end{equation}
for all outcomes $a_1,a_2,a_3\in\{1,2\}$ and all permutations $\pi$ of $\{1,2,3\}$, i.e., all ways of assigning a different outcome $\pi(x)$ of Bob to each of Alice's settings $x$. For four outcomes of Bob, all normals reproduce, up to relabelling and merging Bob's outcomes, the conditions above, as the exact enumeration shows (Appendix~\ref{app:enumeration}).

Each of these conditions has to hold for every setting $y$ of Bob. Letting Bob's settings run over all POVMs, we can therefore replace the right-hand sides of the pair and triple conditions by their maximum, and that of Eq.~\eqref{eq:upper} by its minimum. Since the pair and triple conditions involve a single outcome of Bob, their maximum is the trace of the positive part of an operator, as for binary measurements in Sec.~\ref{sec:quantum}. In Eq.~\eqref{eq:upper}, the minimum runs over Bob's three-outcome POVMs $\{N_b\}_{b=1}^3$. Since relabelling the outcomes of a POVM gives another POVM, to compute this minimum we can take $\pi$ to be the identity. By Eq.~\eqref{eq:quantum_criterion}, the correlations of a pure state are thus local for all measurements of Bob if and only if there exists a probability distribution $q$ with $\sum_\lambda q_\lambda\mathbf d_\lambda=\mathbf p_A$ such that
\begin{align}
    q(\lambda_x=a,\lambda_{x'}=a') &\ge \max_{0\le N_b\le\mathds 1}\mathrm{Tr}\,[(\rho_{a|x}+\rho_{a'|x'}-\rho_B)\,N_b]=\mathrm{Tr}\big[(\rho_{a|x}+\rho_{a'|x'}-\rho_B)_+\big],
    \label{eq:pauli_pair}\\
    q(\lambda_1=a_1,\lambda_2=a_2,\lambda_3=a_3) &\ge \max_{0\le N_b\le\mathds 1}\mathrm{Tr}\,\bigg[\bigg(\sum_{x=1}^{3}\rho_{a_x|x}-2\rho_B\bigg)N_b\bigg]=\mathrm{Tr}\bigg[\bigg(\sum_{x=1}^{3}\rho_{a_x|x}-2\rho_B\bigg)_+\bigg],
    \label{eq:pauli_triple}\\
    q(\lambda_1=a_1,\lambda_2=a_2,\lambda_3=a_3) &\le \min_{\{N_x\}}\sum_{x=1}^{3}\mathrm{Tr}[N_x\,\rho_{a_x|x}].
    \label{eq:pauli_upper}
\end{align}

It remains to find, for every pure state, a distribution $q$ that satisfies Eqs.~\eqref{eq:pauli_pair}--\eqref{eq:pauli_upper}. All pure states for which Alice's reduced state is $\rho_A=\frac12(\mathds 1+\sum_x r_x\sigma_x)$ differ only by an isometry on Bob's side, which he can absorb into his measurements. Locality for all measurements of Bob therefore depends on the state only through the Bloch vector $\mathbf r=(r_1,r_2,r_3)$, $|\mathbf r|\le1$. Alice's marginals are $p_A(a|x)=\frac12[1+(-1)^{a-1}\eta r_x]$, and we take the distribution in which her outcomes for the three settings are independent,
\begin{equation}
    q(\lambda_1=a_1,\lambda_2=a_2,\lambda_3=a_3)=\prod_{x=1}^{3}p_A(a_x|x).
    \label{eq:pauli_model}
\end{equation}
This choice reproduces Alice's marginals by construction, and in Appendix~\ref{app:pauli} we show that it satisfies Eqs.~\eqref{eq:pauli_pair}--\eqref{eq:pauli_upper} for every Bloch vector $\mathbf r$ and every $\eta\le1/\sqrt2$. We thus obtain the following result.

\begin{result}\label{res:pauli}
Let Alice perform the three noisy Pauli measurements with $\eta\le1/\sqrt2$. Then the resulting correlations are Bell-local for every shared state and all measurements of Bob.
\end{result}

The proof in Appendix~\ref{app:pauli} also shows which conditions limit locality. At $\eta=1/\sqrt2$, only the pair conditions~\eqref{eq:pauli_pair} become tight, and only for the maximally entangled state, $\mathbf r=0$, in agreement with the violation of the CHSH inequality by two of the measurements for $\eta>1/\sqrt2$. The conditions that involve all three measurements, Eqs.~\eqref{eq:pauli_triple} and~\eqref{eq:pauli_upper}, hold strictly for every state. Locality is thus limited by pairs of measurements only, even though the three measurements are not jointly measurable. Finally, Sec.~\ref{sec:quantum} guarantees that at most $|\Lambda|-D+1=5$ settings of Bob are needed to reveal nonlocality in this scenario, but for $\eta>1/\sqrt2$ the two settings of the CHSH inequality already suffice.

\section{Discussion}\label{sec:discussion}
We have proposed a one-sided approach to characterising Bell (non)-local correlations. For a given distribution $q$ over Alice's deterministic strategies, the joint probabilities that a local model can reproduce for a single setting of Bob form a polytope, the one-sided Bell polytope. Its facet normals depend only on Alice's scenario and on the number of Bob's outcomes, while the positions of its facets depend linearly on $q$. The normals can therefore be computed once for each scenario, and deciding locality becomes the search for a distribution $q$ for which the joint probabilities of every setting of Bob lie in this polytope, which is a linear program. The same linear program also tests the locality of given correlations, such as those observed in a Bell experiment, and can be used instead of the usual test of membership in the local polytope, with a number of conditions that does not grow with the number of Bob's settings, unlike the number of vertices of the local polytope.

We have used this approach to show that three noisy Pauli measurements cannot lead to Bell nonlocality for $\eta\le1/\sqrt2$, for any state and any measurements of Bob, which proves a conjecture of Ref.~\cite{QVB14}. Previous examples of incompatible measurements that cannot lead to Bell nonlocality relied on local models constructed for specific sets of measurements~\cite{QBHB16,BV18,HQB18}, whereas here locality follows from a finite list of conditions that covers every measurement of Bob. Thanks to this construction, we also find that a bounded number of settings of Bob suffices to reveal nonlocality. Since each condition concerns a single setting of Bob, the finitely many normals already bound this number by $|\mathcal Z_{k_B}|$. Helly's theorem reduces it to $|\Lambda|-D+1=\prod_xk_x-\sum_x(k_x-1)$, the number of free parameters of $q$ plus one, which depends only on Alice's scenario (Sec.~\ref{sec:quantum}). For three binary measurements of Alice, five settings thus suffice. The same bound, obtained independently, appears in the recent Ref.~\cite{ZambriniGisin2026}, which also shows that it is tight. Beyond detecting nonlocality, our method also certifies it, since whenever the correlations are nonlocal, the dual linear program yields an explicit Bell inequality that they violate, together with settings of Bob that achieve the violation. 

Zonotopes have recently been used to study steering~\cite{ZZC25} and measurement incompatibility~\cite{CZ26}. Our construction shows that they also arise naturally in Bell nonlocality, and we hope that this geometric point of view will provide a new approach to it. 
The main limitation of the method, shared with the usual approach of enumerating the facets of Bell polytopes, is that the list of normals grows rapidly with Alice's scenario and with the number of Bob's outcomes. Once computed, however, this list covers every measurement of Bob, whatever the number of his settings, whereas the facets of a Bell polytope have to be enumerated again whenever Bob's number of settings changes.
Similarly to the noisy Pauli measurements, the method can be applied to any other set of incompatible measurements of Alice, with any number of settings and outcomes, to decide whether they can lead to Bell nonlocality with a given state, and thus to study further the relation between measurement incompatibility and Bell nonlocality.


\section*{Code and data availability}
The code implementing the method of this work, which was used in particular to obtain the facet normals in Appendix~\ref{app:tables}, is available in Ref.~\cite{OneSidedBellCode}.

\section*{Acknowledgment}
We thank Antonio Ac\'in and Edwin Peter Lobo for fruitful conversations.
A.S. acknowledges financial support through Ayuda PRE2022-101475 financiada por MCIN/AEI/ 10.13039/ 501100011033 y por el FSE+. M.J.R. acknowledges financial support through the Juan de la Cierva postdoctoral fellowship (La ayuda JDC2024-055405-I, financiada por MICIU/AEI/10.13039/501100011033 y por el FSE+). A.S. and M.J.R. acknowledge financial support by the Government of Spain (Severo Ochoa CEX2019-000910-S and FUNQIP), Fundaci\'o Cellex, Fundaci\'o Mir-Puig, Generalitat de Catalunya (CERCA program) and the European Union (NEQST 101080086).

\section*{AI use disclosure}
This project started at the beginning of 2026, and we developed its main ideas without AI tools: the one-sided approach, the zonotope formulation and, for binary outcomes, the quantum criterion, both as a semidefinite program and in closed form. We started using Claude Opus 5.5 only later, to assist with the generalisation to more outcomes, in particular Appendix~A, with developing the code, and with the writing.

\bibliography{references2.bib}

\appendix

\section{Enumeration of the facet normals}\label{app:enumeration}
In this appendix, we show that the facet normals in $\mathcal Z_{k_B}$ can be obtained from the extreme rays of a polyhedral cone, which can be enumerated exactly. We then derive the conditions used in Sec.~\ref{sec:pauli} from the normals of the $(3,2,k_B)$ scenario.

\paragraph*{Cone of normals.}
We start from Eq.~\eqref{eq:support_function_general}, which gives $h_q(\boldsymbol\zeta)$, the largest value attainable in the direction $\boldsymbol\zeta$, as a sum over the strategies $\lambda$,
\begin{equation}
    h_q(\boldsymbol\zeta)=\sum_\lambda q_\lambda f_\lambda(\boldsymbol\zeta),\qquad f_\lambda(\boldsymbol\zeta):=\max\{0,\mathbf z_1\cdot\mathbf d_\lambda,\ldots,\mathbf z_{k_B-1}\cdot\mathbf d_\lambda\}.
    \label{eq:f_lambda}
\end{equation}
Each strategy contributes, with weight $q_\lambda$, the largest value $f_\lambda(\boldsymbol\zeta)$ that Bob's response to $\lambda$ can give. This value is the smallest that an auxiliary variable $u_\lambda$ can take under the $k_B$ linear inequalities $u_\lambda\ge0$ and $u_\lambda\ge\mathbf z_b\cdot\mathbf d_\lambda$, with $b=1,\ldots,k_B-1$, one for each outcome. Collecting these inequalities for all strategies, we obtain the polyhedral cone
\begin{equation}
    C:=\big\{(\boldsymbol\zeta,\mathbf u)\in\mathbb R^{(k_B-1)D}\times\mathbb R^{|\Lambda|}\;:\;u_\lambda\ge0\ \text{and}\ u_\lambda\ge\mathbf z_b\cdot\mathbf d_\lambda\ \text{for all }\lambda\in\Lambda\text{ and }b<k_B\big\},
    \label{eq:cone}
\end{equation}
where $\mathbf u:=(u_\lambda)_{\lambda\in\Lambda}$.

Since $C$ depends neither on $q$ nor on Bob's measurements, each of its elements $(\boldsymbol\zeta,\mathbf u)$ defines, for every distribution $q$, the inequality $\boldsymbol\zeta\cdot V\le\sum_\lambda q_\lambda u_\lambda$. This inequality holds at every point of $P(q)$, because $\boldsymbol\zeta\cdot V\le h_q(\boldsymbol\zeta)=\sum_\lambda q_\lambda f_\lambda(\boldsymbol\zeta)$ and $f_\lambda(\boldsymbol\zeta)\le u_\lambda$. Positive multiples of $(\boldsymbol\zeta,\mathbf u)$ define the same inequality, so each such inequality corresponds to a half-line of $C$ from the origin. For $\boldsymbol\zeta\neq0$, the smallest values $u_\lambda=f_\lambda(\boldsymbol\zeta)$ give the inequality $\boldsymbol\zeta\cdot V\le h_q(\boldsymbol\zeta)$, and the hyperplane $\boldsymbol\zeta\cdot V=h_q(\boldsymbol\zeta)$ touches $P(q)$. At the corresponding element $(\boldsymbol\zeta,\mathbf f(\boldsymbol\zeta))$ of $C$, with $\mathbf f(\boldsymbol\zeta):=(f_\lambda(\boldsymbol\zeta))_{\lambda\in\Lambda}$, each $u_\lambda$ equals the largest value that Bob's response to $\lambda$ can give.

\paragraph*{Extreme rays and facets.}
An extreme ray of $C$ is a half-line of $C$ from the origin whose points cannot be written as the sum of two elements of $C$, unless both lie on this half-line. Equivalently, a nonzero element of $C$ lies on an extreme ray if and only if $N-1$ linearly independent inequalities of $C$ hold with equality there, where $N:=(k_B-1)D+|\Lambda|$ is the number of variables, so that these equalities determine its half-line~\cite{Fukuda96}. Since the inequality defined by a sum of two elements of $C$ is the sum of their inequalities, the extreme rays correspond to the inequalities that cannot be split into two others, that is, to the facet inequalities. More precisely, for every distribution $q$ with positive weights, the extreme rays of $C$ with $\boldsymbol\zeta\neq0$ are exactly the half-lines through the points $(\boldsymbol\zeta,\mathbf f(\boldsymbol\zeta))$ with $\boldsymbol\zeta\in\mathcal Z_{k_B}$. Computing the extreme rays of a polyhedral cone from its inequalities is a well-studied problem, with exact methods such as the double-description method~\cite{Motzkin53,Fukuda96}, so this correspondence allows us to compute the facet normals in $\mathcal Z_{k_B}$.

Note that, in general, a split of an inequality into two valid ones need not correspond to a split in $C$, because the elements of $C$ carry a separate bound for each strategy, whereas the inequality only involves their sum weighted by $q$. Here, however, it always does. If $\boldsymbol\zeta\cdot V\le h_q(\boldsymbol\zeta)$ is the sum of $\boldsymbol\zeta'\cdot V\le h_q(\boldsymbol\zeta')$ and $\boldsymbol\zeta''\cdot V\le h_q(\boldsymbol\zeta'')$, with $\boldsymbol\zeta=\boldsymbol\zeta'+\boldsymbol\zeta''$, the bounds add up, $h_q(\boldsymbol\zeta)=h_q(\boldsymbol\zeta')+h_q(\boldsymbol\zeta'')$. This is a single equation for all strategies together,
\begin{equation}
    \sum_\lambda q_\lambda\big[f_\lambda(\boldsymbol\zeta')+f_\lambda(\boldsymbol\zeta'')-f_\lambda(\boldsymbol\zeta)\big]=0,
\end{equation}
whereas splitting $(\boldsymbol\zeta,\mathbf f(\boldsymbol\zeta))$ in $C$ into $(\boldsymbol\zeta',\mathbf f(\boldsymbol\zeta'))$ and $(\boldsymbol\zeta'',\mathbf f(\boldsymbol\zeta''))$ requires every bracket to vanish separately. Since the maximum of a sum does not exceed the sum of the maxima, every bracket is non-negative. As all weights $q_\lambda$ are positive, the equation then forces every bracket to vanish, and $(\boldsymbol\zeta,\mathbf f(\boldsymbol\zeta))$ is the sum of $(\boldsymbol\zeta',\mathbf f(\boldsymbol\zeta'))$ and $(\boldsymbol\zeta'',\mathbf f(\boldsymbol\zeta''))$ in $C$. The extreme rays of $C$ thus give all the facet normals, and only them.

For binary measurements of Bob, the extreme rays of $C$ recover the condition of Sec.~\ref{sec:binary} that the facet normals are orthogonal to $D-1$ linearly independent vectors $\mathbf d_\lambda$. Each strategy indeed contributes only two inequalities, $u_\lambda\ge0$ and $u_\lambda\ge\mathbf z\cdot\mathbf d_\lambda$. At a point $(\mathbf z,\mathbf f(\mathbf z))$, at least one of them holds with equality, and both do exactly when $\mathbf z\cdot\mathbf d_\lambda=0$. Of the $N-1=D+|\Lambda|-1$ linearly independent equalities required for an extreme ray, $|\Lambda|$ always hold, one for each strategy, and the remaining $D-1$ must come from strategies with $\mathbf z\cdot\mathbf d_\lambda=0$ and linearly independent vectors $\mathbf d_\lambda$.

\paragraph*{$(3,2,k_B)$ Example.}
We compute the extreme rays of $C$ with Normaliz~\cite{Bruns2010}, through its Python interface PyNormaliz. In the $(3,2,k_B)$ scenario, this gives 40, 150 and 508 facet normals for $k_B=2$, 3 and 4 outcomes of Bob, respectively.

For binary measurements, Table~\ref{tab:322_normals} lists one normal from each pair $\pm\mathbf z$, since $\mathbf z$ and $-\mathbf z$ are related by relabelling Bob's outcomes. For $\mathbf z=(-1,1,1,0)^T$, for instance, $\mathbf z\cdot\mathbf v_1^{(y)}=p(1,1|1,y)+p(1,1|2,y)-p_B(1|y)$, while $\mathbf z\cdot\mathbf d_\lambda$ is positive only for $\lambda_1=\lambda_2=1$, where it equals 1, so that $h_q(\mathbf z)=q(\lambda_1=1,\lambda_2=1)$. Eq.~\eqref{eq:binary_criterion} then becomes
\begin{equation}
    q(\lambda_1=1,\lambda_2=1)\ge p(1,1|1,y)+p(1,1|2,y)-p_B(1|y),
\end{equation}
the pair condition in Eq.~\eqref{eq:pair} for $x=1$, $x'=2$ and $a=a'=b=1$. In the same way, $\mathbf z=(-2,1,1,1)^T$ gives $h_q(\mathbf z)=q(\lambda_1=\lambda_2=\lambda_3=1)$ and the triple condition in Eq.~\eqref{eq:triple} for $a_1=a_2=a_3=b=1$.

For three outcomes of Bob, 48 of the 150 normals have nonzero and pairwise distinct components, while the others reproduce conditions for two outcomes. Table~\ref{tab:upper_normals} lists one of these 48 normals for each choice of $a_1,a_2,a_3$, with $\pi$ the identity, and the others follow by relabelling Bob's outcomes, which changes $\pi$. For the first row, $\mathbf z_1\cdot\mathbf d_\lambda$ is positive only for $\lambda_1=2$ and $\lambda_3=1$, and $\mathbf z_2\cdot\mathbf d_\lambda$ only for $\lambda_2=2$ and $\lambda_3=1$, where they equal 1. Hence $f_\lambda(\boldsymbol\zeta)=1$ for the strategies $(1,2,1)$, $(2,1,1)$ and $(2,2,1)$, and $f_\lambda(\boldsymbol\zeta)=0$ otherwise, so that Eq.~\eqref{eq:general_criterion} reads
\begin{equation}
    p(1,1|3,y)-p(1,1|1,y)+p(1,2|3,y)-p(1,2|2,y)\le q_{(1,2,1)}+q_{(2,1,1)}+q_{(2,2,1)}.
\end{equation}
Since the four strategies with $\lambda_3=1$ together have the weight $p_A(1|3)$, by Eq.~\eqref{eq:q_marginals}, this is the condition in Eq.~\eqref{eq:upper} for $a_1=a_2=a_3=1$ and $\pi$ the identity. For four outcomes of Bob, all 508 normals have a vanishing or repeated component, so that no new conditions appear.
\newpage

\section{Facet normals of the (3,2,2) and (3,2,3) scenarios}\label{app:tables}
Here we give the normals of the two scenarios (3,2,2) and (3,2,3).
\begin{table*}[hbt!]
    \caption{The eight deterministic strategies of Alice in the $(3,2,2)$ scenario (columns) and one normal from each of the 20 pairs $\pm\mathbf{z}$ in $\mathcal{Z}$ (rows). Each entry is $\mathbf{z}\cdot\mathbf{d}_\lambda$; the row for $-\mathbf{z}$ follows by flipping all signs. The zeros in each row mark the strategies whose vectors $\mathbf{d}_\lambda$ are orthogonal to $\mathbf{z}$. By Eq.~\eqref{eq:support_function}, $h_q(\mathbf{z})$ can be computed as the sum of the positive entries of the row, each multiplied by the weight $q_\lambda$ of its strategy.}
    \label{tab:322_normals}
    \centering
    \renewcommand{\arraystretch}{1.2}
    \setlength{\tabcolsep}{5pt}
    \begin{tabular}{l|c|cccccccc}
        \hline\hline
         & $\lambda$ & $(1,1,1)$ & $(1,1,2)$ & $(1,2,1)$ & $(2,1,1)$ & $(1,2,2)$ & $(2,1,2)$ & $(2,2,1)$ & $(2,2,2)$\\
         & $\mathbf{d}_\lambda^{\mathsf T}$ & $(1,1,1,1)$ & $(1,1,1,0)$ & $(1,1,0,1)$ & $(1,0,1,1)$ & $(1,1,0,0)$ & $(1,0,1,0)$ & $(1,0,0,1)$ & $(1,0,0,0)$\\ \hline
         & $\mathbf{z}^{\mathsf T}$ & \multicolumn{8}{c}{$\mathbf{z}\cdot\mathbf{d}_\lambda$}\\ \hline
        positivity & $(0,1,0,0)$ & $1$ & $1$ & $1$ & $0$ & $1$ & $0$ & $0$ & $0$\\
         & $(0,0,1,0)$ & $1$ & $1$ & $0$ & $1$ & $0$ & $1$ & $0$ & $0$\\
         & $(0,0,0,1)$ & $1$ & $0$ & $1$ & $1$ & $0$ & $0$ & $1$ & $0$\\
         & $(-1,1,0,0)$ & $0$ & $0$ & $0$ & $-1$ & $0$ & $-1$ & $-1$ & $-1$\\
         & $(-1,0,1,0)$ & $0$ & $0$ & $-1$ & $0$ & $-1$ & $0$ & $-1$ & $-1$\\
         & $(-1,0,0,1)$ & $0$ & $-1$ & $0$ & $0$ & $-1$ & $-1$ & $0$ & $-1$\\ \hline
        pair (Eq.~\eqref{eq:pair}) & $(0,1,-1,0)$ & $0$ & $0$ & $1$ & $-1$ & $1$ & $-1$ & $0$ & $0$\\
         & $(0,1,0,-1)$ & $0$ & $1$ & $0$ & $-1$ & $1$ & $0$ & $-1$ & $0$\\
         & $(0,0,1,-1)$ & $0$ & $1$ & $-1$ & $0$ & $0$ & $1$ & $-1$ & $0$\\
         & $(-1,1,1,0)$ & $1$ & $1$ & $0$ & $0$ & $0$ & $0$ & $-1$ & $-1$\\
         & $(-1,1,0,1)$ & $1$ & $0$ & $1$ & $0$ & $0$ & $-1$ & $0$ & $-1$\\
         & $(-1,0,1,1)$ & $1$ & $0$ & $0$ & $1$ & $-1$ & $0$ & $0$ & $-1$\\ \hline
        triple (Eq.~\eqref{eq:triple}) & $(-2,1,1,1)$ & $1$ & $0$ & $0$ & $0$ & $-1$ & $-1$ & $-1$ & $-2$\\
         & $(-1,1,1,-1)$ & $0$ & $1$ & $-1$ & $-1$ & $0$ & $0$ & $-2$ & $-1$\\
         & $(-1,1,-1,1)$ & $0$ & $-1$ & $1$ & $-1$ & $0$ & $-2$ & $0$ & $-1$\\
         & $(-1,-1,1,1)$ & $0$ & $-1$ & $-1$ & $1$ & $-2$ & $0$ & $0$ & $-1$\\
         & $(0,1,-1,-1)$ & $-1$ & $0$ & $0$ & $-2$ & $1$ & $-1$ & $-1$ & $0$\\
         & $(0,-1,1,-1)$ & $-1$ & $0$ & $-2$ & $0$ & $-1$ & $1$ & $-1$ & $0$\\
         & $(0,-1,-1,1)$ & $-1$ & $-2$ & $0$ & $0$ & $-1$ & $-1$ & $1$ & $0$\\
         & $(1,-1,-1,-1)$ & $-2$ & $-1$ & $-1$ & $-1$ & $0$ & $0$ & $0$ & $1$\\ \hline\hline
    \end{tabular}
\end{table*}

\begin{table}[htb!]
    \caption{One normal $\boldsymbol\zeta=(\mathbf z_1,\mathbf z_2)$ for each condition in Eq.~\eqref{eq:upper} with $\pi$ the identity, in the $(3,2,3)$ scenario. The other 40 normals with nonzero and pairwise distinct components follow by relabelling Bob's outcomes.}
    \label{tab:upper_normals}
    \begin{ruledtabular}
    \begin{tabular}{ccc}
        $(a_1,a_2,a_3)$ & $\mathbf z_1^T$ & $\mathbf z_2^T$\\ \hline
        $(1,1,1)$ & $(0,-1,0,1)$ & $(0,0,-1,1)$\\
        $(1,1,2)$ & $(1,-1,0,-1)$ & $(1,0,-1,-1)$\\
        $(1,2,1)$ & $(0,-1,0,1)$ & $(-1,0,1,1)$\\
        $(1,2,2)$ & $(1,-1,0,-1)$ & $(0,0,1,-1)$\\
        $(2,1,1)$ & $(-1,1,0,1)$ & $(0,0,-1,1)$\\
        $(2,1,2)$ & $(0,1,0,-1)$ & $(1,0,-1,-1)$\\
        $(2,2,1)$ & $(-1,1,0,1)$ & $(-1,0,1,1)$\\
        $(2,2,2)$ & $(0,1,0,-1)$ & $(0,0,1,-1)$
    \end{tabular}
    \end{ruledtabular}
\end{table}
\newpage
\section{Proof of Result~\ref{res:pauli}}\label{app:pauli}

In this appendix, we provide a proof for Result~\ref{res:pauli}. Thus, we need to show that, for every $\eta\le1/\sqrt2$, the product distribution~\eqref{eq:pauli_model} satisfies Eqs.~\eqref{eq:pauli_pair}--\eqref{eq:pauli_upper} for every pure state. We first express these conditions through operators on Alice's qubit, and then treat the pair conditions, the triple conditions and the upper bounds in turn.

We write Alice's reduced state as $\rho_A=\frac12(\mathds 1+\sum_xr_x\sigma_x)$, with Bloch vector $\mathbf r$, $|\mathbf r|\le1$ and eigendecomposition $\rho_A=\sum_ip_i\ket{i}\bra{i}_A$. As shown in Sec.~\ref{sec:pauli}, the conditions depend on the shared state only through $\rho_A$, so that we can take the state in its Schmidt form,
\begin{equation}
    \ket{\psi}=\sum_{i=1,2}\sqrt{p_i}\,\ket{i}_A\ket{i}_B.
    \label{eq:app_state}
\end{equation}
For an operator $G$ on Alice's side, the corresponding operator on Bob's side is then
\begin{equation}
    \mathrm{Tr}_A\big[(G\otimes\mathds 1)\ket{\psi}\bra{\psi}\big]=\sum_{i,j}\sqrt{p_ip_j}\,\braket{j|G|i}\,\ket{i}\bra{j}_B=\big(\rho_A^{1/2}\,G\,\rho_A^{1/2}\big)^T.
\end{equation}
Since a transposition changes neither the eigenvalues of an operator nor the set of POVMs, we can omit it and rewrite Eqs.~\eqref{eq:pauli_pair}--\eqref{eq:pauli_upper} as
\begin{align}
    q(\lambda_x=a,\lambda_{x'}=a') &\ge \mathrm{Tr}\big[\big(\rho_A^{1/2}\,(M_{a|x}+M_{a'|x'}-\mathds 1)\,\rho_A^{1/2}\big)_+\big],
    \label{eq:app_pair}\\
    q(\lambda_1=a_1,\lambda_2=a_2,\lambda_3=a_3) &\ge \mathrm{Tr}\bigg[\bigg(\rho_A^{1/2}\,\bigg(\sum_{x=1}^3M_{a_x|x}-2\cdot\mathds 1\bigg)\,\rho_A^{1/2}\bigg)_+\bigg],
    \label{eq:app_triple}\\
    q(\lambda_1=a_1,\lambda_2=a_2,\lambda_3=a_3) &\le \min_{\{N_x\}}\sum_{x=1}^3\mathrm{Tr}\big[\rho_A^{1/2}\,M_{a_x|x}\,\rho_A^{1/2}\, N_x\big].
    \label{eq:app_upper}
\end{align}
Finally, we write the marginals of Alice's measurements $M_{a|x}=\frac12[\mathds 1+(-1)^{a-1}\eta\,\sigma_x]$ as $p_A(a_x|x)=\mathrm{Tr}[\rho_AM_{a_x|x}]=\frac12(1+\mu_x)$ with $\mu_x=(-1)^{a_x-1}\,\eta\,r_x$, which satisfy $|\mu_x|\le\eta$ and $\sum_x\mu_x^2=\eta^2|\mathbf r|^2\le\eta^2$. Using the definition of $\mu_x$, we can rewrite the product distribution~\eqref{eq:pauli_model} and its marginal as
\begin{equation}
    q(\lambda_1=a_1,\lambda_2=a_2,\lambda_3=a_3)=\frac18\prod_{x=1}^3(1+\mu_x),\qquad q(\lambda_x=a_x,\lambda_{x'}=a_{x'})=\frac14(1+\mu_x)(1+\mu_{x'}).
    \label{eq:app_model}
\end{equation}

\paragraph*{Pair conditions.}
For two settings $x\neq x'$ and fixed outcomes $a_x=a$ and $a_{x'}=a'$, the operator in Eq.~\eqref{eq:app_pair}, $G=M_{a|x}+M_{a'|x'}-\mathds 1=\frac\eta2[(-1)^{a-1}\sigma_x+(-1)^{a'-1}\sigma_{x'}]$, has eigenvalues $\pm\eta/\sqrt2$ and thus $\det G=-\frac{\eta^2}2$. The operator $\rho_A^{1/2}\,G\,\rho_A^{1/2}$ has trace $\mathrm{Tr}[\rho_AG]=\frac12(\mu_x+\mu_{x'})$ and determinant $\det\rho_A\det G=-\frac{\eta^2}8(1-|\mathbf r|^2)\le0$, so that it has at most one positive eigenvalue, and the trace of its positive part is equal to its largest eigenvalue,
\begin{equation}
    \begin{split}
    \mathrm{Tr}\big[\big(\rho_A^{1/2}\,G\,\rho_A^{1/2}\big)_+\big]&=\frac12\Big[\mathrm{Tr}[\rho_AG]+\sqrt{\mathrm{Tr}[\rho_AG]^2-4\det\rho_A\det G}\,\Big]\\
    &=\frac14\Big[\mu_x+\mu_{x'}+\sqrt{(\mu_x+\mu_{x'})^2+2\eta^2(1-|\mathbf r|^2)}\,\Big].
    \end{split}
\end{equation}
Substituting this and Eq.~\eqref{eq:app_model} into Eq.~\eqref{eq:app_pair}, we obtain $1+\mu_x\mu_{x'}\ge\sqrt{(\mu_x+\mu_{x'})^2+2\eta^2(1-|\mathbf r|^2)}$. Both sides are non-negative, so we can square them and bring all terms to the left-hand side, obtaining the condition
\begin{equation}
    1-2\eta^2+\mu_x^2\mu_{x'}^2+2\eta^2|\mathbf r|^2-\mu_x^2-\mu_{x'}^2\ge0.
\end{equation}
Its left-hand side satisfies
\begin{equation}
    1-2\eta^2+\mu_x^2\mu_{x'}^2+2\eta^2|\mathbf r|^2-\mu_x^2-\mu_{x'}^2\ge1-2\eta^2+\mu_x^2\mu_{x'}^2+\eta^2|\mathbf r|^2\ge1-2\eta^2+\eta^2|\mathbf r|^2,
\end{equation}
where in the first step we used that $\mu_x^2+\mu_{x'}^2=\eta^2(r_x^2+r_{x'}^2)\le\eta^2|\mathbf r|^2$. For $\eta\le1/\sqrt2$, the last expression is non-negative and vanishes only for $\eta=1/\sqrt2$ and $\mathbf r=0$, where the left-hand side vanishes as well. The condition Eq.~\eqref{eq:app_pair} is thus always satisfied for $\eta\le1/\sqrt2$, and it is tight only for $\eta=1/\sqrt2$ and $\mathbf r=0$.

\paragraph*{Triple conditions.}
Let $\mathbf n=\frac1{\sqrt3}\big((-1)^{a_1-1},(-1)^{a_2-1},(-1)^{a_3-1}\big)$ and $\bar\mu=\frac13\sum_x\mu_x$, so that $\mathbf n\cdot\mathbf r=\sqrt3\,\bar\mu/\eta$. We rewrite the operator in Eq.~\eqref{eq:app_triple} as
\begin{equation}
    G=\sum_xM_{a_x|x}-2\cdot\mathds 1=-\frac12\,\mathds 1+\frac\eta2\sum_x(-1)^{a_x-1}\sigma_x=-\frac12\,\mathds 1+\frac{\sqrt3\,\eta}2\sum_kn_k\sigma_k,
\end{equation}
which has eigenvalues $-\frac12\pm\frac{\sqrt3}2\eta$ and eigenprojectors $\frac12(\mathds 1\pm\sum_kn_k\sigma_k)$. For $\eta\le1/\sqrt3$, both eigenvalues are non-positive, so that the right-hand side of Eq.~\eqref{eq:app_triple} vanishes and the condition holds trivially. 
For $\eta>1/\sqrt3$, only the larger eigenvalue, $\frac{\sqrt3\,\eta-1}2$, is positive, so that the positive part of $G$ is
\begin{equation}
    G \leq G_+=\frac{\sqrt3\,\eta-1}4\Big(\mathds 1+\sum_kn_k\sigma_k\Big).
\end{equation}
The right-hand side of Eq.~\eqref{eq:app_triple} therefore satisfies
\begin{equation}
    \begin{split}
    \mathrm{Tr}\big[\big(\rho_A^{1/2}\,G\,\rho_A^{1/2}\big)_+\big]&\le\mathrm{Tr}\big[\big(\rho_A^{1/2}\,G_+\,\rho_A^{1/2}\big)_+\big]=\mathrm{Tr}\big[\rho_A^{1/2}\,G_+\,\rho_A^{1/2}\big]\\
    &=\mathrm{Tr}[\rho_AG_+]=\frac{\sqrt3\,\eta-1}4\Big(1+\frac{\sqrt3\,\bar\mu}\eta\Big),
    \end{split}
\end{equation}
where we used that $\rho_A^{1/2}G_+\rho_A^{1/2}\ge0$ is positive, thus it is its own positive part together with the cyclicity of the trace. For the left-hand side, we expand the product in Eq.~\eqref{eq:app_model},
\begin{equation}
    \begin{split}
    \prod_x(1+\mu_x)&=1+\sum_x\mu_x+\sum_{x<x'}\mu_x\mu_{x'}+\mu_1\mu_2\mu_3\\
    &=1+\sum_x\mu_x+\frac12\Big[\Big(\sum_x\mu_x\Big)^2-\sum_x\mu_x^2\Big]+\mu_1\mu_2\mu_3\\
    &=1+3\bar\mu+\frac12\Big(9\bar\mu^2-\sum_x\mu_x^2\Big)+\mu_1\mu_2\mu_3\\
    &\ge1+3\bar\mu+\frac92\bar\mu^2-\frac{\eta^2}2-\Big(\frac\eta{\sqrt3}\Big)^3,
    \end{split}
\end{equation}
where we used that $\sum_x\mu_x^2\le\eta^2$ and $|\mu_1\mu_2\mu_3|\leq(\eta/\sqrt3)^3$.
Indeed, $|\mu_1\mu_2\mu_3|=(\mu_1^2\mu_2^2\mu_3^2)^{1/2}\le(\frac13\sum_x\mu_x^2)^{3/2}\le(\eta/\sqrt3)^3$, where we used that the geometric mean is at most the arithmetic one, $(\mu_1^2\mu_2^2\mu_3^2)^{1/3}\le\frac13\sum_x\mu_x^2$. 
Recalling that $\prod_x(1+\mu_x)=8\,q(\lambda_1=a_1,\lambda_2=a_2,\lambda_3=a_3)$ and multiplying both bounds by $8$, we find that Eq.~\eqref{eq:app_triple} holds whenever
\begin{equation}
    1+3\bar\mu+\frac92\bar\mu^2-\frac{\eta^2}2-\Big(\frac\eta{\sqrt3}\Big)^3\ge2\big(\sqrt3\,\eta-1\big)\Big(1+\frac{\sqrt3\,\bar\mu}\eta\Big),
\end{equation}
or, equivalently, whenever
\begin{equation}
    \frac92\bar\mu^2+\Big(\frac{2\sqrt3}\eta-3\Big)\bar\mu+3-2\sqrt3\,\eta-\frac{\eta^2}2-\frac{\eta^3}{3\sqrt3}\geq 0,
\end{equation}
whose left-hand side is quadratic in $\bar\mu$. 
Its discriminant,
\begin{equation}
    \Delta(\eta)=\frac{12}{\eta^2}-\frac{12\sqrt3}{\eta}-45+36\sqrt3\,\eta+9\eta^2+2\sqrt3\,\eta^3,
\end{equation}
which increases monotonically with $\eta$ for $\eta\ge1/\sqrt3$, indeed
\begin{equation}
    \frac{d\Delta}{d\eta}=\frac{12(\sqrt3\,\eta-2)}{\eta^3}+36\sqrt3+18\eta+6\sqrt3\,\eta^2\ge18\eta+6\sqrt3\,\eta^2>0,
\end{equation}
where we used that in the considered range $\sqrt3\,\eta-2\ge-1$ and $\eta^{-3}\le3\sqrt3$. Hence, for $1/\sqrt3<\eta\le1/\sqrt2$, we have $\Delta(\eta)\le\Delta(1/\sqrt2)=(13\sqrt6-33)/2<0$, and the quadratic is positive for all $\bar\mu$. This proves that in this range of $\eta$ Eq.~\eqref{eq:app_triple} is always satisfied.

\paragraph*{Upper bounds.}
Given an operator $L$ such that $L\le M_{a_x|x}$ for all $x$, every POVM $\{N_x\}_{x=1}^3$ satisfies
\begin{equation}
    \sum_x\mathrm{Tr}\big[\rho_A^{1/2}\,M_{a_x|x}\,\rho_A^{1/2}\,N_x\big]\ge\sum_x\mathrm{Tr}\big[\rho_A^{1/2}\,L\,\rho_A^{1/2}\,N_x\big]=\mathrm{Tr}[\rho_AL].
\end{equation}
We can thus use $\mathrm{Tr}[\rho_AL]$ to bound the right-hand side of Eq.~\eqref{eq:app_upper} from below. 
As an ansatz, we take $L$ as a combination of $\mathds 1$ and $\sum_kn_k\sigma_k$, with the same unit vector $\mathbf n$ as for the triple conditions,
\begin{equation}
    L=\frac12\Big[(1-c)\,\mathds 1+\Big(\sqrt2\,\bar\mu+\frac{\eta}{\sqrt3}\Big)\sum_kn_k\sigma_k\Big],\qquad c=\sqrt{2\bar\mu^2+\tfrac23\eta^2}.
\end{equation}
We start by proving that this ansatz satisfies $L\le M_{a_x|x}$ for all $x$, for any outcomes $a_1,a_2,a_3$ and any value of $\bar\mu$, and is thus a valid choice. To do so, note that $M_{a_x|x}-L=\frac12\big[c\,\mathds 1+\sum_kv_k\sigma_k\big]$, with $v_k=(-1)^{a_x-1}\eta\,\delta_{kx}-(\sqrt2\,\bar\mu+\eta/\sqrt3)\,n_k$, has eigenvalues $\frac12(c\pm|\mathbf v|)$, which are non-negative if and only if $|\mathbf v|\le c$. Since $|\mathbf n|=1$ and $(-1)^{a_x-1}n_x=1/\sqrt3$, we have
\begin{equation}
    |\mathbf v|^2=\eta^2-\frac{2\eta}{\sqrt3}\Big(\sqrt2\,\bar\mu+\frac{\eta}{\sqrt3}\Big)+\Big(\sqrt2\,\bar\mu+\frac{\eta}{\sqrt3}\Big)^2=2\bar\mu^2+\frac23\eta^2=c^2,
\end{equation}
and the eigenvalues of $M_{a_x|x}-L$ are $c$ and $0$. Using $\mathrm{Tr}[\rho_A\sigma_k]=r_k$ and $\mathbf n\cdot\mathbf r=\sqrt3\,\bar\mu/\eta$, we obtain
\begin{equation}
    \begin{split}
    \min_{\{N_x\}}\sum_{x=1}^3\mathrm{Tr}\big[\rho_A^{1/2}\,M_{a_x|x}\,\rho_A^{1/2}\,N_x\big]\ge\mathrm{Tr}[\rho_AL]&=\frac12\Big[1-c+\Big(\sqrt2\,\bar\mu+\frac{\eta}{\sqrt3}\Big)\,\mathbf n\cdot\mathbf r\Big]\\
    &=\frac12\Big[1+\bar\mu+\frac{\sqrt6}{\eta}\,\bar\mu^2-c\Big]\\
    &\ge\frac12-\frac{\eta}{\sqrt6}+\frac{\bar\mu}2+\frac{\sqrt6}{4\eta}\,\bar\mu^2,
    \end{split}
\end{equation}
where in the last step we used $c=\eta\,\sqrt{2/3}\,\sqrt{1+3\bar\mu^2/\eta^2}\le\eta\,\sqrt{2/3}+\frac{\sqrt6}{2\eta}\,\bar\mu^2$, which follows from $\sqrt{1+\tau}\le1+\tau/2$. For the left-hand side of Eq.~\eqref{eq:app_upper}, we use that the geometric mean of $1+\mu_1$, $1+\mu_2$ and $1+\mu_3$ is at most their arithmetic mean, $1+\bar\mu$, that is, $\prod_x(1+\mu_x)\le(1+\bar\mu)^3$, so that Eq.~\eqref{eq:app_model} gives $q(\lambda_1=a_1,\lambda_2=a_2,\lambda_3=a_3)\le\frac18(1+\bar\mu)^3$. Using the bounds we found, we obtain that Eq.~\eqref{eq:app_upper} holds whenever
\begin{equation}
    \frac18(1+\bar\mu)^3\le\frac12-\frac{\eta}{\sqrt6}+\frac{\bar\mu}2+\frac{\sqrt6}{4\eta}\,\bar\mu^2
\end{equation}
or, equivalently, whenever
\begin{equation}
    \frac38-\frac{\eta}{\sqrt6}+\frac{\bar\mu-\bar\mu^3}8+\Big(\frac{\sqrt6}{4\eta}-\frac38\Big)\bar\mu^2\ge0.
\end{equation}
Its left-hand side satisfies
\begin{equation}
    \frac38-\frac{\eta}{\sqrt6}+\frac{\bar\mu-\bar\mu^3}8+\Big(\frac{\sqrt6}{4\eta}-\frac38\Big)\bar\mu^2\ge\frac38-\frac{\eta}{\sqrt6}-\frac{\eta}{8\sqrt3}\ge\frac38-\frac1{2\sqrt3}-\frac1{8\sqrt6}\approx0.035>0,
\end{equation}
where we dropped the last term, which is non-negative since $\sqrt6/(4\eta)>3/8$, and used $\bar\mu-\bar\mu^3=\bar\mu(1-\bar\mu^2)\ge-|\bar\mu|\ge-\eta/\sqrt3$. The first of these inequalities holds since $0<1-\bar\mu^2\le1$, and the second since $(\sum_x\mu_x)^2\le3\sum_x\mu_x^2\le3\eta^2$. Finally, we used that the expression decreases with $\eta$ and $\eta\le1/\sqrt2$. This proves Eq.~\eqref{eq:app_upper} is always satisfied in the considered range.

\end{document}